\documentclass[11pt,letterpaper]{article}

\usepackage[margin=1in]{geometry}

\usepackage{amsmath,amssymb,amsthm,mathtools}
\usepackage{lmodern}
\usepackage{microtype}

\usepackage{booktabs,longtable,array,tabularx}
\usepackage{graphicx}
\usepackage{tikz}
\usetikzlibrary{arrows.meta}
\usepackage{placeins}
\graphicspath{{figures/}}

\usepackage{xcolor}
\newcommand{\rev}[1]{{\color{black}#1}} % revisions from the 2026-11-03 review
\usepackage{enumitem}
\usepackage{xurl}

\usepackage{hyperref}
\usepackage{bookmark}
\usepackage[capitalise,nameinlink,noabbrev]{cleveref}

\newcommand{\PaperTitle}{Parallel Composition of Quantum Differential Privacy: The Role of Measurement Restrictions}
\newcommand{\PaperAuthorsPDF}{Ji Guan and Yecheng Qin} % Plain text for PDF metadata

\hypersetup{
  colorlinks=true,
  linkcolor=blue!55!black,
  citecolor=blue!55!black,
  urlcolor=blue!55!black,
  pdftitle={\PaperTitle},
  pdfauthor={\PaperAuthorsPDF}
}
\setlist{topsep=4pt,partopsep=0pt,itemsep=2pt,parsep=0pt}

\newtheorem{theorem}{Theorem}[section]
\newtheorem{proposition}[theorem]{Proposition}
\newtheorem{lemma}[theorem]{Lemma}
\newtheorem{corollary}[theorem]{Corollary}
\theoremstyle{definition}
\newtheorem{definition}[theorem]{Definition}
\newtheorem{remark}[theorem]{Remark}

\newcommand{\Dep}{\mathrm{Dep}} % qubit depolarizing channel \Dep_p
\newcommand{\Tr}{\operatorname{Tr}}
\newcommand{\id}{\operatorname{id}}
\newcommand{\rank}{\operatorname{rank}}

\begin{document}

\hypersetup{pageanchor=false}
\begin{titlepage}
  \thispagestyle{empty}
  \begin{center}
    {\LARGE\bfseries \PaperTitle\par}
    \vspace{1.3cm}
    {\large
      Ji Guan \quad Yecheng Qin\\[0.6em]
      Institute of Software, Chinese Academy of Sciences\\
      Beijing, China\par}
  \end{center}
  \vspace{1.2cm}
  % Keep the abstract's existing environment in sections/abstract.tex.
  % This input should include the abstract only, not \maketitle or a new title page.
  \begin{abstract}
Parallel composition is a basic principle of classical differential privacy:
mechanisms acting on disjoint parts of a dataset admit a joint guarantee that is
exactly as strong as the weakest component. For quantum channels, independently
acting components may receive entangled inputs, and their outputs may be read by
collective measurements, so whether the classical maximum rule survives is not
clear. We study this question under the local-operation notion of neighboring
states of Aaronson and Rothblum~\cite{AaronsonRothblum2019}, a natural quantum extension of classical
single-record adjacency, and formulate the analysis in terms of the full privacy
profile, which captures pure and approximate quantum differential privacy at
once. For channels whose changed input register is a qubit, we characterize the
profile exactly through semidefinite programs on two-dimensional subspaces of
the unchanged registers, with dual certificates that verify a privacy guarantee
without a search over inputs. We prove that the entire profile obeys the
maximum rule against product, LOCC (local operations and classical
communication), separable, and PPT (positive partial transpose) measurements,
for arbitrary entangled inputs and with no privacy assumption; in particular,
the composite is exactly as pure-private as its least private component.
Against unrestricted global measurements the rule fails already for two copies
of the depolarizing channel with parameter $1/5$. We bound the loss by an
explicit factor determined by the pure-privacy factors of the unchanged
channels, and recover the maximum rule whenever these factors are at most $2$,
which for depolarizing channels is exactly the entanglement-breaking regime
$p\geq2/3$. Finally, at $\varepsilon=0$ the privacy profile is the dual of a
quantum transport norm on states. Our characterization computes this dual by
four-dimensional semidefinite programs, and the norm contracts under every
tensor product of qubit channels by a coefficient we determine exactly, which
sharpens a recent condition for noisy circuits to forget their input.
\end{abstract}

\end{titlepage}
\hypersetup{pageanchor=true}

\setcounter{page}{1}
\pagestyle{plain}

\section{Introduction}\label{sec:introduction}

Differential privacy~\cite{DworkMcSherryNissimSmith2006,DworkRoth2014} is the standard framework for protecting individuals in statistical data analysis. Its basic tool is randomization: a private algorithm adds noise large enough to mask the contribution of any single individual, yet small enough that aggregate statistics remain accurate, so whatever an adversary learns from the output, it would have learned almost as well had that individual's data been different. The guarantee depends on the algorithm alone, not on the adversary's power or side information. The framework has a mature theory of mechanisms, composition, and accounting, and is deployed at scale, from the published statistics of the 2020 U.S. Census~\cite{Abowd2018} to the collection of usage data by Google, Apple, and Microsoft~\cite{ErlingssonPihurKorolova2014,AppleDP2017,DingKulkarniYekhanin2017}.

Formally, the data of $n$ individuals form a dataset $x=(x_1,\ldots,x_n)$, and $x\simeq x'$ are \emph{neighbors} if they differ in one record. A randomized algorithm, or \emph{mechanism}, $\mathcal A$ is \emph{$(\varepsilon,\delta)$-differentially private} if
\begin{equation}
\Pr[\mathcal A(x)\in S]\leq e^{\varepsilon}\Pr[\mathcal A(x')\in S]+\delta
\label{eq:intro-dp}
\end{equation}
for all neighbors $x\simeq x'$ and all sets $S$ of outputs, called \emph{events}. Here $\varepsilon$ bounds the multiplicative change of every event probability, $\delta$ is an additive slack, and $\delta=0$ is \emph{pure} privacy. The Laplace mechanism shows the calibration: to release a count, it adds noise of scale $1/\varepsilon$, independent of $n$. Since the two parameters trade off, it is convenient to fix $\gamma=e^{\varepsilon}\geq1$ and record the smallest admissible slack,
\begin{equation}
\Delta_{\mathcal A}(\gamma)\coloneqq\sup_{x\simeq x'}\ \sup_{S}\ \bigl(\Pr[\mathcal A(x)\in S]-\gamma\Pr[\mathcal A(x')\in S]\bigr).
\label{eq:intro-profile}
\end{equation}
This is the \emph{privacy profile}~\cite{BalleBartheGaboardi2018}, which records every $(\varepsilon,\delta)$ guarantee at once; the least $\gamma$ with $\Delta_{\mathcal A}(\gamma)=0$ is $e^{\varepsilon^*}$, where $\varepsilon^*$ is the best pure-privacy parameter.

Much of the practical value of differential privacy comes from \emph{composition}, which combines guarantees for simple mechanisms into guarantees for larger systems. In \emph{sequential composition}, several mechanisms act on the \emph{same} dataset, so all of them see a change of one record and the losses accumulate: releasing the outputs of $(\varepsilon_j,\delta_j)$-private mechanisms is $(\sum_j\varepsilon_j,\sum_j\delta_j)$-private~\cite{DworkRoth2014}, and advanced composition and privacy accounting improve on this sum~\cite{DworkRothblumVadhan2010,KairouzOhViswanath2015,AbadiEtAl2016,Mironov2017,DongRothSu2022}. In \emph{parallel composition}~\cite{McSherry2009}, the mechanisms act on \emph{disjoint} parts of the data, so a change of one record is seen by only one of them and the losses do not accumulate: the composite is exactly as private as its least private component.

Parallel composition is the subject of this paper. The mechanisms $\mathcal A_1,\ldots,\mathcal A_n$ act on disjoint parts of the data with independent randomness, $\mathcal A(x)=(\mathcal A_1(x_1),\ldots,\mathcal A_n(x_n))$, and a change of record $i$ is seen by $\mathcal A_i$ alone. The guarantee follows by conditioning on the outputs of the mechanisms that do not see the change. Fix $i$, and split the output of $\mathcal A$ as $(y,z)$, where $y$ is the output of $\mathcal A_i$ and $z$ collects the outputs of all other mechanisms. Once $z$ is fixed, an event $S$ about the whole output becomes an event about $y$ alone, the \emph{slice} $S_z=\{y:(y,z)\in S\}$. If $x\simeq x'$ differ in record $i$, the other mechanisms receive identical inputs, so $z$ has the same distribution $P(z)$ under $x$ and under $x'$, and
\begin{equation}
\Pr[\mathcal A(x)\in S]-\gamma\Pr[\mathcal A(x')\in S]
=\sum_{z}P(z)\bigl(\Pr[\mathcal A_i(x_i)\in S_z]-\gamma\Pr[\mathcal A_i(x'_i)\in S_z]\bigr)
\leq\Delta_{\mathcal A_i}(\gamma),
\label{eq:intro-classical-proof}
\end{equation}
since each term in parentheses is at most $\Delta_{\mathcal A_i}(\gamma)$ and the weights $P(z)$ sum to one. Observing only the output of $\mathcal A_i$ shows that the bound is attained, so
\begin{equation}
\Delta_{\mathcal A}(\gamma)=\max_{1\leq i\leq n}\Delta_{\mathcal A_i}(\gamma)\qquad\text{for all }\gamma\geq1.
\label{eq:intro-maximum-rule}
\end{equation}
We call this identity the \emph{maximum rule}. It holds for the entire profile, for pure and approximate privacy alike, and it is what makes partition-based designs cheap: a histogram, a query split by user groups, or a computation distributed over parties that each hold their own data can be certified component by component, at the cost of the worst component rather than the sum.

The success of differential privacy makes it natural to seek the same guarantee for quantum computation. Quantum machine learning proposes to process sensitive classical data on quantum hardware~\cite{BiamonteEtAl2017}, and such data does not become less sensitive when encoded into quantum states; as quantum data from sensors, networks, or states held by different parties becomes the input of computations, the information to be protected may itself be quantum. Quantum hardware also comes with its own randomness: the noise of near-term devices~\cite{Preskill2018}, such as depolarizing noise, can serve as a privacy mechanism, playing the role that added noise plays classically~\cite{ZhouYing2017,DuHsiehLiuTaoLiu2021}. Differential privacy has even become a tool within quantum information itself, through its connection to gentle measurement and shadow tomography~\cite{AaronsonRothblum2019}. In most of these settings the input consists of many registers, such as the qubits of one device or the systems held by different parties, each processed by its own noisy component. Parallel composition is therefore as basic a question for quantum differential privacy as it is classically: do the guarantees of the components still combine according to the maximum rule~\eqref{eq:intro-maximum-rule}?

To pose the question, one needs a quantum analogue of definition~\eqref{eq:intro-dp}. \emph{Quantum differential privacy} (QDP) provides it: datasets become quantum states, the quantum analogue of probability distributions; mechanisms become \emph{quantum channels}, the most general physical transformations of states, which include the action of noise; and events become \emph{effects}, the quantum version of yes/no tests: matrices $M$ with eigenvalues in $[0,1]$, written $0\preceq M\preceq I$, where $A\preceq B$ means that $B-A$ is positive semidefinite, accepting a state $\omega$ with probability $\Tr(M\omega)$. Classical events are diagonal effects; the off-diagonal entries of a general effect let it detect \emph{coherence}, that is, superpositions of basis states. A quantum channel $\mathcal A$ is \emph{$(\varepsilon,\delta)$-QDP} if
\begin{equation}
\Tr[M\mathcal A(\rho)]\leq e^{\varepsilon}\Tr[M\mathcal A(\sigma)]+\delta
\label{eq:intro-qdp}
\end{equation}
for all neighboring input states $\rho$ and $\sigma$ and all effects $M$. The definition is complete once one specifies which states count as neighbors, and this is the central modeling choice.

Existing notions differ mainly in this choice. Zhou and Ying~\cite{ZhouYing2017} introduced the first, under which two states are neighbors when their trace distance, the quantum analogue of total variation distance, is at most a threshold $\tau$; this relation also underlies the verification algorithms of Guan et al.~\cite{GuanFangHuangYing2023}. Quantum local differential privacy (QLDP)~\cite{AngrisaniKashefi2025,GuanOptimalQLDP2025} declares every pair of inputs neighbors, and other frameworks let the user specify the protected pairs, through data encodings~\cite{AngrisaniDoostiKashefi2023} or the secret pairs of quantum pufferfish privacy~\cite{NuradhaGoldfeldWilde2024}. The tools developed for these notions, information-theoretic~\cite{HircheRouzeFranca2023} or spectral~\cite{GuanFangHuangYing2023}, are not designed to express \emph{where} in a multipartite input a change takes place. Trace-distance adjacency protects states that are \emph{close}; parallel composition is about \emph{location}, since the argument~\eqref{eq:intro-classical-proof} rests on the fact that a change of record $i$ is seen by $\mathcal A_i$ alone.

Classical adjacency has exactly this structure: it is \emph{discrete} and \emph{local}, changing one record arbitrarily and nothing else. The quantum relation with this structure is that of Aaronson and Rothblum~\cite{AaronsonRothblum2019}, which we adopt: states of $n$ registers are \emph{neighbors at register $i$}, written $\rho\sim_i\sigma$, if one is obtained from the other by a channel acting on register $i$ alone, and the input may be arbitrarily \emph{entangled}. This relation and trace-distance adjacency are incomparable. The phase flip $|1\rangle\mapsto-|1\rangle$ on the first qubit of $|\phi^+\rangle=(|00\rangle+|11\rangle)/\sqrt2$ produces the orthogonal state $|\phi^-\rangle$, although both have the same \emph{marginal} $I/2$ on each qubit, so trace-distance adjacency with any threshold $\tau<1$ does not regard them as neighbors; conversely, rotating both qubits of $|00\rangle$ by a small angle keeps the state close but is not a local operation on either register. Local-operation adjacency extends classical adjacency: if each channel measures its register in a fixed basis and outputs a classical sample, then for arbitrary inputs the quantum profile coincides with the classical profile~\eqref{eq:intro-profile}, whatever measurement is applied to the outputs, and the maximum rule holds (\cref{prop:classical-reduction}). New phenomena can therefore arise only from coherence, which enters in two ways: through entangled inputs, whose correlations a local operation can change without changing any marginal, and through the measurements that read the outputs.

The second way has no classical analogue: what a quantum observer can learn depends on how the output is \emph{measured}. A measurement is a collection of effects $\{M_z\}$ with $\sum_zM_z=I$, and outcome $z$ occurs with probability $\Tr(M_z\omega)$. Privacy must hold against every event an observer can produce, so the guarantee depends on the measurements available, which matters when the output sites are held at different locations. Following Matthews, Wehner, and Winter~\cite{MatthewsWehnerWinter2009}, we compare five classes of observers. \emph{Product} observers measure each site separately and combine the outcomes classically; \emph{LOCC} observers (local operations and classical communication) measure site by site in rounds, each choice depending on the outcomes communicated so far. These two model parties that can talk only over a classical channel. \emph{Separable} (SEP) observers may use any effect that is a sum of tensor products of positive operators, and \emph{PPT} (positive partial transpose) observers any effect that stays positive under \emph{partial transposition} on a single site; these are mathematical relaxations of LOCC, defined by conditions on the effect alone, so a guarantee against PPT observers applies to LOCC observers. Finally, ALL observers collect all output sites in a quantum memory and measure them jointly. Thus $\mathrm{Product}\subseteq\mathrm{LOCC}\subseteq\mathrm{SEP}\subseteq\mathrm{PPT}\subseteq\mathrm{ALL}$, and the inclusions matter: some pairs of states are perfectly distinguishable by a global measurement but barely by LOCC, or even PPT, measurements~\cite{MatthewsWehnerWinter2009}. We write $\Delta^{\mathsf M}_{\mathcal A}$ for the profile in which only the events available to observers in a class $\mathsf M$ are allowed.

Why does the classical argument fail for a global observer? Let $\mathcal A=\mathcal A_1\otimes\cdots\otimes\mathcal A_n$ apply $\mathcal A_j$ to register $j$, and let $\rho\sim_i\sigma$. The first step of~\eqref{eq:intro-classical-proof} survives: the two outputs have the same marginal on every site other than $i$, the analogue of the common weights $P(z)$. The second step does not. Classically, $P(z)$ is attached to a definite value $z$ of the other outputs. Quantumly, the other sites need not have definite values at all: entanglement survives the channels as correlations with no classical counterpart, a local operation can change exactly these correlations without altering either marginal, and a joint measurement can read them, whereas conditioning on the other outputs means measuring them first, which destroys the correlations. This is why site-by-site observers see the classical rule while a global observer need not, and the obstacle is not a weakness of the proof: the maximum rule is false for some observers.

Privacy in practice comes from noise on individual qubits, such as depolarizing, dephasing, and amplitude-damping noise~\cite{ZhouYing2017,DuHsiehLiuTaoLiu2021,HircheRouzeFranca2023,GuanOptimalQLDP2025}, and a system that applies such noise independently to many qubits is a tensor product of qubit channels, the natural first case and the one in which we obtain exact answers. The basic example is the qubit \emph{depolarizing channel}
\[
\Dep_p(X)=(1-p)X+p\Tr(X)\frac{I}{2},\qquad0<p\leq1,
\]
which replaces its input by $I/2$ with probability $p$; on its own, no event is ever more than $(2-p)/p$ times likelier under one input than another, and this factor is $9$ at $p=1/5$. Apply $\Dep_{1/5}$ to each qubit of $|\phi^+\rangle$, and compare the result with that of a suitable channel applied first to one qubit: an event requiring a joint measurement has probability $0.602$ on one output and $0.0612$ on the other, a ratio above $9.8$ (\cref{prop:depol-separation}), yet no LOCC or PPT observer can exhibit a ratio above $9$ (\cref{thm:restricted-maximum}). The same channels on the same inputs are private exactly as the classical rule predicts against one observer and strictly less private against another.

Existing composition results for quantum differential privacy do not capture this phenomenon. They assume product inputs~\cite{HircheRouzeFranca2023,AlabiNuradha2026}, a high-privacy regime~\cite{BhaleraoNuradhaLeditzky2026}, or trace-distance neighbors~\cite{GuanFangHuangYing2023}, and none of them compares classes of observers. Parallel composition under local-operation adjacency, with entangled inputs and observers of different measurement power, is therefore open. Three questions arise, and the first is a prerequisite for the other two: with entangled inputs, even evaluating the profile at one register is a nonconvex optimization over local channels and input states.
\begin{enumerate}[label=(Q\arabic*),leftmargin=*]
\item How can the profile of a channel at one register be computed when inputs may be entangled?
\item For which observers does the maximum rule survive entangled inputs?
\item Against unrestricted observers, how large can the loss be, and when does it vanish?
\end{enumerate}

\subsection{Our Results}
\label{subsec:intro-results}

We answer these questions for tensor products of qubit channels with arbitrary, possibly entangled, inputs, and we then show that the same tools settle questions outside privacy, about quantum optimal transport. We first fix the notation; \cref{sec:preliminaries} gives the formal definitions.

\paragraph{Mechanisms, observers, and profiles.} A mechanism is a channel $\mathcal A=\mathcal A_1\otimes\cdots\otimes\mathcal A_n$ in which $\mathcal A_j$ acts on register $j$. For a class $\mathsf M$ of observers, $\mathsf E(\mathsf M)$ denotes the set of events, that is, effects, that observers in $\mathsf M$ can produce. The privacy profile of $\mathcal A$ at register $i$ against $\mathsf M$ is
\[
\Delta^{\mathsf M}_{\mathcal A,i}(\gamma)\coloneqq\sup_{\rho\sim_i\sigma}\ \sup_{M\in\mathsf E(\mathsf M)}\Tr\bigl[M\bigl(\mathcal A(\rho)-\gamma\mathcal A(\sigma)\bigr)\bigr],\qquad\gamma\geq1,
\]
the quantum counterpart of~\eqref{eq:intro-profile}: it is the smallest slack $\delta$ for which the QDP inequality~\eqref{eq:intro-qdp} holds with $e^\varepsilon=\gamma$, for neighbors at register $i$ and the events available to the observer. We call the quantity inside the suprema the \emph{deficit} of the event on the pair. The overall profile is $\Delta^{\mathsf M}_{\mathcal A}(\gamma)=\max_i\Delta^{\mathsf M}_{\mathcal A,i}(\gamma)$, and $\mathcal A$ is $(\varepsilon,\delta)$-QDP against $\mathsf M$ exactly when $\Delta^{\mathsf M}_{\mathcal A}(e^\varepsilon)\leq\delta$. (For PPT we require positivity under partial transposition only across single-site cuts, the choice most favorable to the observer; see \cref{subsec:measurement-classes}.)

For each component, the \emph{standalone profile} $\Delta_j(\gamma)$ is the profile of $\mathcal A_j$ used alone, against all measurements. With a single register every pair of inputs is neighboring, so $\Delta_j$ is the profile of $\mathcal A_j$ in the sense of QLDP. The \emph{pure-privacy factor} $r_j$ is the smallest $\gamma$ with $\Delta_j(\gamma)=0$: no event is ever more than $r_j$ times likelier under one input to $\mathcal A_j$ than under another, so $r_j$ is a single number measuring how private $\mathcal A_j$ is; for the depolarizing channel, $r=(2-p)/p$. Feeding a product input that changes only register $i$, and measuring only site $i$, shows that
\[
\Delta^{\mathsf M}_{\mathcal A}(\gamma)\geq\max_j\Delta_j(\gamma)
\]
for every class $\mathsf M$. The maximum rule against $\mathsf M$ is the reverse inequality.

\begin{theorem}[Main results, informal]
\label{thm:intro-informal}
\leavevmode
\begin{enumerate}[label=(\roman*),leftmargin=*]
\item \emph{Exact characterization} (\cref{thm:exact-compressed-profile}). For every channel whose changed input register is a qubit, and for every class of observers, the profile at that register equals the optimum of a family of semidefinite programs (SDPs) on the four-dimensional space $\mathbb C^2\otimes\mathbb C^2$, one for each event of the class and each two-dimensional subspace of the unchanged registers; the dimensions of the other registers and of the outputs are arbitrary. Every value is certified by an explicit dual operator.
\item \emph{Restricted observers} (\cref{thm:restricted-maximum}). For every tensor product of qubit channels, arbitrary entangled inputs, and every $\mathsf M\in\{\mathrm{Product},\mathrm{LOCC},\mathrm{SEP},\mathrm{PPT}\}$,
\[
\Delta^{\mathsf M}_{\mathcal A}(\gamma)=\max_j\Delta_j(\gamma)\qquad\text{for all }\gamma\geq1.
\]
\item \emph{Global observers} (\cref{prop:depol-separation,thm:unrestricted-approx-composition,cor:unrestricted-maximum-profile}). For tensor products of qubit channels, the maximum rule fails against ALL, already for two depolarizing qubits. Quantitatively, let
\[
g(r)\coloneqq\max\Bigl\{1,\frac{2r-1}{3}\Bigr\},\qquad G_i\coloneqq\prod_{j\neq i}g(r_j).
\]
If $\mathcal A_i$ is $(\log\gamma,\delta)$-QDP, that is, $(\varepsilon,\delta)$-QDP with $\gamma=e^{\varepsilon}$, and $r_j<\infty$ for all $j\neq i$, then $\mathcal A$ is $(\log(\gamma G_i),G_i\delta)$-QDP at register $i$ against all measurements. In particular, the maximum rule holds against all measurements whenever every $r_j\leq2$.
\end{enumerate}
\end{theorem}

\paragraph{(i) Computing the profile.} Before one can compare observers, one must be able to evaluate a profile, and this is already nontrivial: the supremum runs over all channels $\Phi$ on the changed register and all input states, and the resulting set of neighboring pairs is not convex. Previously, the profile at a register could only be bracketed, from below by the standalone profile and from above by the profile over all pairs of inputs, and the two bounds can be far apart. The spectral criterion of Guan et al.~\cite{GuanFangHuangYing2023} evaluates the profile over trace-distance neighbors, but extreme eigenvalues do not determine the value over locally reachable pairs, where what matters is how an event correlates the changed register with the rest. Our characterization replaces local reachability by a convex condition, equality of the marginals on the unchanged registers, and proves that this relaxation loses nothing once the problem is compressed to a two-dimensional subspace of the unchanged registers, giving programs of dimension at most four however large the unchanged system is (\cref{sec:characterization}). Their duals have a direct privacy meaning: a dual solution is an operator $Z$ on the unchanged registers that certifies the privacy inequality for every pair of inputs at once (\cref{cor:privacy-certificates}), and for two depolarizing qubits each certificate consists of two real numbers (\cref{cor:depol-scalar}). Certificates complement the verification algorithms of Guan et al.~\cite{GuanFangHuangYing2023}, which search for violations: a violation shows that a claimed guarantee fails, and a certificate shows that it holds.

\paragraph{(ii) The maximum rule for restricted observers.} Part (ii) is our main positive result, and three features distinguish it from earlier composition results. First, it holds for arbitrary entangled inputs; existing quantum parallel-composition statements assume product inputs~\cite{HircheRouzeFranca2023,AlabiNuradha2026} or a high-privacy regime~\cite{BhaleraoNuradhaLeditzky2026}, and Alabi and Nuradha show that without some such assumption composition can fail completely~\cite{AlabiNuradha2026}. Second, it needs no privacy assumption at all: the components may have any profiles. Third, it is an identity of entire profiles, so it yields, for instance, that $\mathcal A$ is $(\max_j\varepsilon_j,\max_j\delta_j)$-QDP whenever each $\mathcal A_j$ is $(\varepsilon_j,\delta_j)$-QDP (\cref{cor:restricted-parameters}), and for pure privacy it reads $\varepsilon^*_{\mathsf M}(\mathcal A)=\max_j\log r_j$: the composite is exactly as pure-private as its least private component, the quantum form of the classical fact. The PPT case is the strongest statement, since PPT contains the other three restricted classes. PPT observers can outperform LOCC observers at distinguishing states~\cite{MatthewsWehnerWinter2009}, yet for parallel composition they gain nothing at any $\gamma$: after compression only a two-dimensional piece of the unchanged side enters, and there a PPT event is separable, so to the changed channel it looks like a classical mixture of local tests, exactly as in the classical proof. The condition in (ii) concerns the \emph{observer} only, not the channels or the privacy level, so the classical design principle carries over verbatim whenever the outputs are read by parties that can only communicate classically. Parts of (ii) extend beyond qubit channels (\cref{tab:restricted-extensions}): the SEP case holds for changed inputs of any dimension with a qubit output, and the Product case holds in all dimensions.

\paragraph{(iii) Global observers.} Part (iii) opens with the example above: at $p=1/5$ and $\gamma=9$ the PPT profile is $0$, whereas the entangled event gives $\Delta^{\mathrm{ALL}}(9)\geq32/625>0$ (\cref{prop:depol-separation}). This shows that the hypothesis on the observer in (ii) cannot be dropped, even for two copies of the most common noise channel. A separation alone would leave open whether such losses are an accident of one example; the accompanying bound shows that the loss is controlled. The coefficient $g(r_j)$ is the price of replacing the unchanged channel $\mathcal A_j$ by a \emph{measure-and-prepare} channel, one that measures its input and prepares an output depending on the outcome, and $G_i$ is the total price for the channels other than $\mathcal A_i$. The precise statement gives the parameters
\[
\gamma'=\frac{\gamma G_i}{1+(G_i-1)\delta},\qquad\delta'=\frac{G_i\delta}{1+(G_i-1)\delta},
\]
which are slightly better than $(\gamma G_i,G_i\delta)$. Only the unchanged channels need finite pure-privacy factors; the changed channel may be merely approximately private. In the pure case the theorem bounds the pure-privacy parameter itself, $e^{\varepsilon^*_{\mathrm{ALL}}(\mathcal A)}\leq\max_i r_i\prod_{j\neq i}g(r_j)$, which the worked example below evaluates for two depolarizing qubits. The coefficient $g(r)$ is optimal for a single channel, and $g(r)=1$ exactly when $r\leq2$, in which case the unchanged channels are \emph{entanglement breaking}: their outputs are never entangled with anything, whatever the input, and the maximum rule returns. The proof gives slightly more: whenever the unchanged channels are entanglement breaking, in any dimension, a global observer sees exactly the maximum rule (\cref{rem:eb-unchanged}). For depolarizing channels, $r\leq2$ means $p\geq2/3$, exactly the regime in which $\Dep_p$ is entanglement breaking~\cite{HorodeckiShorRuskai2003}, and matching the threshold at which Bhalerao, Nuradha, and Leditzky show that sufficiently private QLDP channels break entanglement~\cite{BhaleraoNuradhaLeditzky2026}. \Cref{tab:depolarizing-panorama} summarizes the picture for this family.

\begin{table}[t]
\centering
\small
\caption{Parallel composition of depolarizing qubits $\Dep_p^{\otimes n}$, $n\geq2$, with standalone factor $r=(2-p)/p$. ``Maximum rule'' means that the profile equals the standalone profile of one qubit for all $\gamma\geq1$, and ``fails'' means that it is strictly larger for some $\gamma$. The threshold $p_\star\approx0.304$, equivalently $r_\star\approx5.57$, is where our explicit witness stops beating the standalone factor (see \cref{thm:restricted-maximum,cor:unrestricted-maximum-profile,subsec:depolarizing-benchmark}).}
\label{tab:depolarizing-panorama}
\begin{tabular}{@{}lccc@{}}
\toprule
Observers & $0<p<p_\star$ & $p_\star\leq p<2/3$ & $2/3\leq p\leq1$\\
 & ($r>r_\star$) & ($2<r\leq r_\star$) & ($r\leq2$)\\
\midrule
Product, LOCC, SEP, PPT & maximum rule & maximum rule & maximum rule\\
ALL & fails & not decided by our bounds & maximum rule\\
\bottomrule
\end{tabular}
\end{table}

\paragraph{Scope of the results.} We emphasize what the results do not say. All three parts assume that the changed register is a qubit, and (ii) and (iii) assume qubit components throughout; \cref{tab:restricted-extensions} records what survives without these assumptions. Part (i) is exact but still variational, and does not by itself give an efficient algorithm. Part (ii) concerns worst-case profiles: PPT observers may do better than Product observers on a fixed pair of states, but their advantage never exceeds what a single component already allows. Part (iii) gives a sufficient condition for the maximum rule against ALL, not a characterization; for depolarizing qubits it leaves the middle column of \cref{tab:depolarizing-panorama} undetermined.

\Cref{tab:composition-comparison} places these results among existing parallel-composition guarantees. The first four rows differ from one another, and from ours, in the pairs of inputs they protect; the last two rows are our results. Taken together, they give a design principle: noisy qubit components can be certified one at a time, and the composite guarantee is exactly the worst component's whenever the outputs are read by parties restricted to local operations and classical communication, or by any PPT measurement; against fully quantum readers, the guarantee degrades by the explicit factor $G_i$, and not at all once the components are noisy enough to break entanglement.

\begin{table}[t]
\centering
\small
\caption{Parallel-composition guarantees for tensor products $\bigotimes_j\mathcal A_j$ of quantum channels. QLDP compares all pairs of inputs. Here $r_j$ is the pure-privacy factor of $\mathcal A_j$, and $G_i=\prod_{j\neq i}g(r_j)$.}
\label{tab:composition-comparison}
\begin{tabularx}{\linewidth}{@{}l>{\raggedright\arraybackslash}X>{\raggedright\arraybackslash}p{2.6cm}>{\raggedright\arraybackslash}X@{}}
\toprule
Work & Neighboring pairs & Observer & Guarantee\\
\midrule
\cite{HircheRouzeFranca2023} & product states, every factor may change & all & parameters add\\
\cite{GuanFangHuangYing2023} & trace distance at most $\tau$ & specified measurements & bound on composed parameters\\
\cite{AlabiNuradha2026} & product neighboring states & all & quantum moments accountant\\
\cite{BhaleraoNuradhaLeditzky2026} & all pairs of joint inputs (QLDP) & all & bounds when $\varepsilon\leq\log\frac{d}{d-1}$\\
\cref{thm:restricted-maximum} & local operation on one register, entangled inputs & Product, LOCC, SEP, PPT & maximum rule, exact\\
\cref{thm:unrestricted-approx-composition} & local operation on one register, entangled inputs & all & factor $G_i$; maximum rule if all $r_j\leq2$\\
\bottomrule
\end{tabularx}
\end{table}

\paragraph{The endpoint $\gamma=1$ and quantum optimal transport.} At $\gamma=1$ the two members of a neighboring pair enter the profile symmetrically, and the profile asks only how far a local change at one register can push the outputs apart. This is a question about distances between states, and it has an answer in a different field. De Palma, Marvian, Trevisan, and Lloyd~\cite{DePalmaMarvianTrevisanLloyd2021} introduced a quantum Wasserstein distance of order one, the \emph{transport norm} $\|\cdot\|_{W_1}$ that charges one unit for every change confined to a single register, together with a variant $\|\cdot\|_{\mathrm{LO}}$ in which the change must be produced by a channel on that register. The variant is generated exactly by our neighboring pairs, so at $\gamma=1$ the profile is the dual of $\|\cdot\|_{\mathrm{LO}}$. Our tools then answer questions about both norms that privacy did not ask. Write $\Theta_i$ for the \emph{Bloch matrix} of a qubit channel $\mathcal E_i$, the $3\times3$ real matrix describing its linear action on Bloch vectors, and $\|\Theta_i\|$ for its largest singular value.

\begin{theorem}[Transport at $\gamma=1$, informal]
\label{thm:intro-transport}
\leavevmode
\begin{enumerate}[label=(\roman*),leftmargin=*]
\item \emph{Exact contraction.} For every tensor product $\mathcal E=\bigotimes_i\mathcal E_i$ of qubit channels, both norms contract by exactly $\max_i\|\Theta_i\|$, independently of the number of qubits and of whether the channels are unital. For amplitude damping with damping probability $\eta$, the coefficient is $\sqrt{1-\eta}$.
\item \emph{The maximum rule at $\gamma=1$.} For every class $\mathsf M$ of observers, $\Delta^{\mathsf M}_{\mathcal A}(1)=\max_i\|\Theta_i\|$.
\item \emph{Two qubits.} On $\mathbb C^2\otimes\mathbb C^2$ the two norms coincide, and in general the dual of $\|\cdot\|_{\mathrm{LO}}$ is computed by four-dimensional SDPs.
\item \emph{Beyond two qubits.} On five qubits there is an $X$ with $\|X\|_{\mathrm{LO}}\geq\frac{96}{95}\|X\|_{W_1}$, and a channel acting inside one register of dimension four can increase $\|\cdot\|_{\mathrm{LO}}$.
\end{enumerate}
\end{theorem}

Part (i) comes from the argument behind the maximum rule, the fact that the unchanged channels pass a neighboring pair to another neighboring pair, combined with a decomposition of any qubit channel, on traceless directions, into a signed average of unitaries. Earlier bounds on the amplitude-damping coefficient exceed $\sqrt{1-\eta}$ by a factor that is $3/2$ at $\eta=5/9$, and a sharp coefficient has a direct use: in a noisy circuit whose layers alternate two-qubit gates and single-qubit noise, the transport norm contracts by $3\sqrt{1-\eta}$ per layer, so the output forgets its input exponentially fast once $\eta>8/9$, improving a recent threshold of $45/49$ for one-dimensional circuits~\cite{ShaoZhaoChengLiu2026}. Part (ii) places the failure in \cref{thm:intro-informal}(iii) precisely: global observers gain nothing at $\gamma=1$, and the asymmetric comparison at $\gamma>1$ is what they exploit. Part (iii) is \cref{thm:intro-informal}(i) read for an arbitrary observable instead of a pullback, and it shows that the comparison constant $3/2$ of~\cite{DePalmaMarvianTrevisanLloyd2021} between the two norms is not attained on two qubits. Part (iv) is a construction: a two-qubit-by-qutrit witness that an equal-marginal pair can move but no local operation can, hidden from every single qubit by a four-qubit code, and then purified inside one register so that discarding a qubit increases the norm. In higher dimensions, therefore, no product of one-site contraction factors can describe $\|\cdot\|_{\mathrm{LO}}$. The details are in \cref{sec:transport}.

\subsection{Technical Overview}
\label{subsec:intro-techniques}

\begin{figure}[t]
\centering
\begin{tikzpicture}[font=\small,>={Stealth[length=2mm]},
  box/.style={draw,rounded corners=2pt,align=center,inner sep=3pt,minimum height=12mm,text width=2.9cm},
  key/.style={box,fill=black!8},
  lab/.style={font=\scriptsize,align=center,text width=1.45cm,inner sep=1pt},
  side/.style={font=\small,anchor=west,inner sep=0pt},
  row/.style={font=\small\bfseries,anchor=east}]
% (a) classical
\node[row] at (-1.65,0) {(a)};
\node[box] (a1) at (0,0) {neighbors $x\simeq x'$\\differ in record $i$};
\node[box] (a2) at (4.85,0) {joint output\\$(y,z)$};
\node[key] (a3) at (9.7,0) {slice $S_z$,\\an event for $\mathcal A_i$};
\draw[->] (a1)--node[lab,above]{other\\inputs\\identical}(a2);
\draw[->] (a2)--node[lab,above]{condition\\on $z$}(a3);
\node[side] at (11.35,0) {$\Rightarrow$ maximum rule};
% (b) restricted observers
\node[row] at (-1.65,-2.4) {(b)};
\node[box] (b1) at (0,-2.4) {entangled input,\\local change\\at register $i$};
\node[box] (b2) at (4.85,-2.4) {compressed to\\$\mathbb C^2\otimes S$,\ $\dim S\leq2$};
\node[key] (b3) at (9.7,-2.4) {$K=\sum_kN_k\otimes F_k$,\\tests $N_k$ for $\mathcal A_i$};
\draw[->] (b1)--node[lab,above]{pure\\source,\\rank $\leq2$}(b2);
\draw[->] (b2)--node[lab,above]{PPT\\$\Rightarrow$ SEP\\in $2\times2$}(b3);
\node[side] at (11.35,-2.4) {$\Rightarrow$ maximum rule};
% (c) global observers
\node[row] at (-1.65,-4.8) {(c)};
\node[box] (c1) at (0,-4.8) {unchanged channels\\$\mathcal A_j$, $j\neq i$};
\node[box] (c2) at (4.85,-4.8) {measure-and-\\prepare maps $\mathcal T_j$};
\node[key] (c3) at (9.7,-4.8) {outcomes $x$,\\events $N_x$ for $\mathcal A_i$};
\draw[->] (c1)--node[lab,above]{sandwich\\factor\\$g(r_j)$}(c2);
\draw[->] (c2)--node[lab,above]{condition\\on $x$}(c3);
\node[side] at (11.35,-4.8) {$\Rightarrow$ factor $G_i$};
\end{tikzpicture}
\caption{Three routes to the standalone guarantee of the changed channel $\mathcal A_i$, which is applied to the shaded objects. (a)~The classical proof~\eqref{eq:intro-classical-proof} conditions on the outputs of the unchanged mechanisms. (b)~For restricted observers, compression makes the event separable while the channels are kept; its product terms play the role of the slices, and the maximum rule holds exactly. (c)~For global observers, the unchanged channels are replaced by measure-and-prepare maps while the event is kept; their outcomes play the role of the slices, at the price $G_i$.}
\label{fig:intro-architecture}
\end{figure}
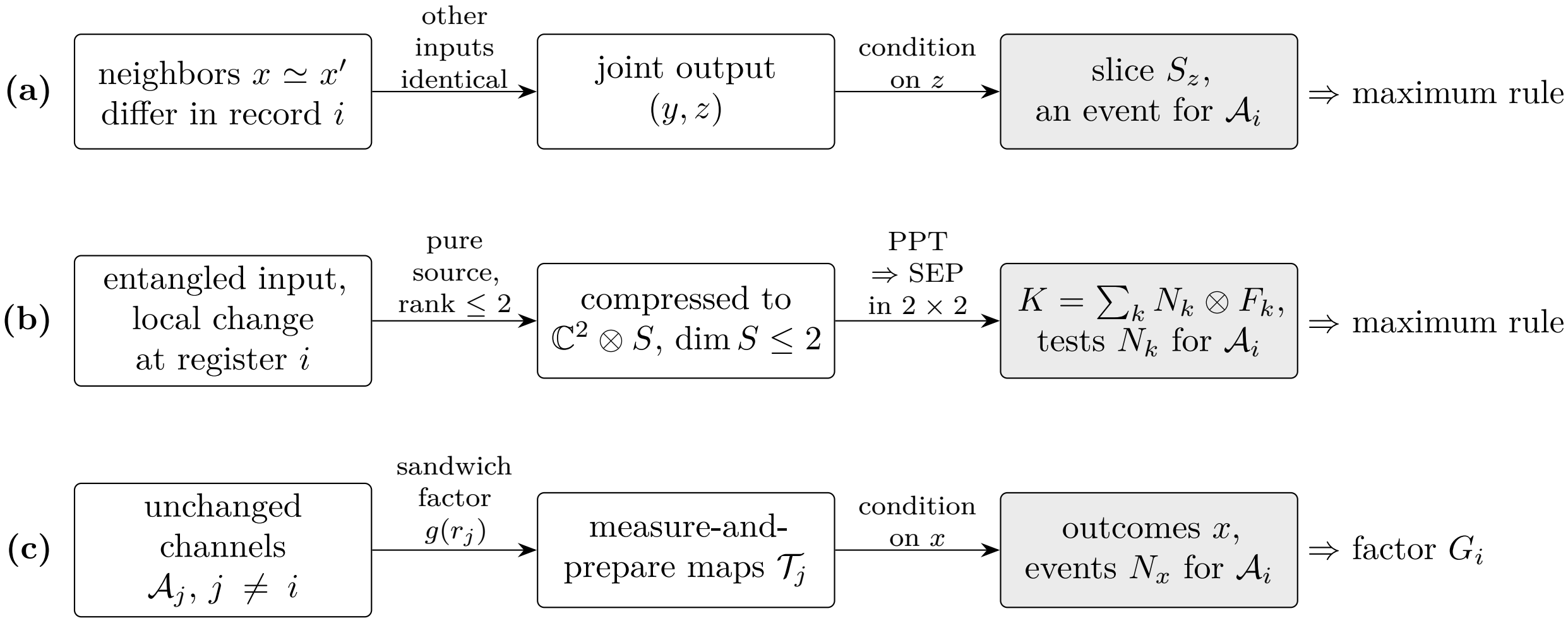

Recall the two steps of the classical proof~\eqref{eq:intro-classical-proof}: equal weights on the unchanged outputs, and conditioning on those outputs. The first step survives in the quantum setting as equality of the marginals on the unchanged sites; the second does not. Each of our techniques supplies a substitute for conditioning, an object on the unchanged side that plays the role of the weights $P(z)$: a \emph{certificate} operator $Z$ for the exact characterization, a \emph{separable decomposition} of the event for restricted observers, and a \emph{measure-and-prepare approximation} of the unchanged channels for global observers. \Cref{fig:intro-architecture} sets the two observer-dependent routes side by side with the classical proof.

We describe the techniques in terms of the \emph{pullback} $B=\mathcal A^\dagger(M)$ of an event, where $\mathcal A^\dagger$ is the adjoint channel. The pullback is the effect on the input side with the same outcome probabilities, $\Tr[M\mathcal A(\omega)]=\Tr[B\omega]$, so the deficit of an event on a pair is $\Tr[B(\rho-\gamma\sigma)]$, and privacy becomes a statement about one operator and two input states.

\subsubsection{Warm-up: Classical Channels}

When every component is a classical randomized algorithm, as in \cref{prop:classical-reduction}, the classical proof goes through: a classical channel measures its input in a fixed basis, so every output is diagonal in a product basis, and every event, however entangled, has the same probabilities as its diagonal part, which a Product observer can realize. On the input side the measurement turns an entangled input into a probability distribution over records, and neighbors at register $i$ give two distributions with the same marginal on the other records, so~\eqref{eq:intro-classical-proof} applies. The techniques below recover this situation, exactly or at a price, when the channels preserve coherence.

\subsubsection{From Local Reachability to Small SDPs}

Fix an event $M$ and its pullback $B$. Neighbors at register $i$ satisfy $\Tr_i\rho=\Tr_i\sigma$, where $\Tr_i$ discards register $i$. Replacing local reachability by this linear condition gives an SDP,
\[
L_{\gamma,i}(B)=\max\bigl\{\Tr[B(\rho-\gamma\sigma)]:\ \Tr_i\rho=\Tr_i\sigma\bigr\},
\]
whose dual asks for the smallest $\delta$ such that $B\preceq I_i\otimes Z\preceq\gamma B+\delta I$ for some Hermitian $Z$ on the unchanged registers (\cref{lem:equal-marginal-duality}). The dual is a privacy certificate: $I_i\otimes Z$ ignores register $i$, so it has the same expectation on any two states with equal marginals, and
\[
\Tr[B\rho]\leq\Tr[(I_i\otimes Z)\rho]=\Tr[(I_i\otimes Z)\sigma]\leq\gamma\Tr[B\sigma]+\delta
\]
is the privacy inequality. Like the weights $P(z)$, the operator $Z$ is the part of the event that depends only on the unchanged side and cannot tell the two inputs apart.

The relaxation is not an arbitrary choice: equal marginals are a linear condition that all locally reachable pairs share, so a certificate for the relaxed problem bounds every neighbor; but it is loose in general, since equal marginals do not imply local reachability. It becomes exact after compression when the changed register is a qubit, for three reasons. Pure sources suffice, because the deficit of $(\rho,(\Phi\otimes\id)(\rho))$ is linear in $\rho$, and a pure state with a qubit at register $i$ lives on $\mathbb C^2\otimes S$ with $\dim S\leq2$ by the Schmidt decomposition (\cref{lem:two-dimensional-reduction}). On this four-dimensional space an extreme optimal pair cannot consist of two mixed states, which would leave room to move both while keeping the marginals equal, so one state is pure (\cref{lem:pure-member-optimality}). Finally, a pure $\rho$ and a purification of $\sigma$ with the same marginal on the unchanged registers differ only by an operation on the remaining systems, by uniqueness of purifications, which yields a channel $\Phi$ on register $i$ with $\sigma=(\Phi\otimes\id)(\rho)$ (\cref{lem:pure-source-reachability}). Every optimal pair of the compressed SDP is therefore a genuine neighboring pair.

The characterization is exact, but not yet an algorithm: there is one SDP for every event and every two-dimensional subspace. For restricted observers the outer search is unnecessary by (ii), and for two depolarizing qubits symmetry collapses it to a single parameter (\cref{cor:depol-sdp}); in general it remains open.

\subsubsection{Restricted Observers: Conditioning through Separable Events}

A separable effect $K=\sum_kN_k\otimes F_k$, with $N_k$ on site $i$ and $F_k\succeq0$ on the other registers, behaves like a conditioned event: $F_k$ is an outcome on the unchanged side and $N_k$ the event tested at site $i$ given that outcome. This is the structure we restore for restricted observers.

Pull a PPT event back only through the unchanged channels and compress it to $\mathbb C^2\otimes S$ as above. Partial transposition at site $i$ commutes with both operations, so the result $K$ and its complement $I-K$ are PPT operators on a space of dimension at most four, where PPT operators are separable by the Peres--Horodecki criterion~\cite{Peres1996,Horodecki1996}. After compression, every PPT event is therefore separable; this is where the qubit assumption and the PPT condition meet, since in larger dimensions there are PPT operators that are not separable.

Separability alone does not finish the proof, because a separable decomposition is not normalized: a separable effect may have total weight anywhere in $[0,2]$, since $K\preceq I$ and the changed site is a qubit. Weighting both inputs by $F_k$ and applying the standalone profile to each term bounds the deficit by $\mu\,\Delta_i(\gamma)$, where the weights sum to some $\mu\in[0,2]$; this suffices when $\mu\leq1$, and when $\mu>1$ the complement $I-K$ has weights $2-\mu<1$, which bounds $K$ through the fact that the two events together have total probability one. One of the two cases always applies, and together they recover the standalone profile with no loss (\cref{lem:binary-separable-event}); this binary argument is the only new ingredient for approximate privacy.

\subsubsection{Global Observers: Making the Unchanged Outputs Classical}

An arbitrary event has no separable structure to exploit, so we approximate the unchanged channels instead of the event. A measure-and-prepare channel records a classical outcome before preparing its output, so its outputs can be conditioned on, exactly as in the classical proof; the question is how much privacy the replacement costs. We compare channels in the \emph{completely positive order}, $\mathcal S\preceq_{\mathrm{CP}}\mathcal T$ if $\mathcal T-\mathcal S$ is completely positive, because our events act jointly on the unchanged outputs and on everything else. For a qubit channel with factor $r$, we construct a single measure-and-prepare map $\mathcal T$ with
\[
\mathcal A^\dagger\preceq_{\mathrm{CP}}\mathcal T\preceq_{\mathrm{CP}}g(r)\,\mathcal A^\dagger
\qquad\text{(\cref{lem:qubit-measure-prepare-sandwich}),}
\]
that is, $\mathcal T$ lies between the true channel and $g(r)$ times it, uniformly over all events. The more private the channel, the closer $g(r)$ is to one, and $g(r)=1$ for $r\leq2$, so the replacement is free exactly where the channel is already entanglement breaking.

The construction reduces to a question about the Choi operator $J$ of the channel, its output on one half of a maximally entangled state, which encodes the channel completely: we need a separable operator between $J$ and $g(r)J$. Local filtering, an invertible transformation on each qubit, brings $J$ to a Bell-diagonal form without changing the best achievable factor~\cite{VerstraeteDehaeneDeMoor2003}; the pure-privacy factor controls a filtering invariant, Hilbert's projective metric, which bounds the Bloch contraction of the Bell-diagonal map by $(r-1)/(r+1)$~\cite{ReebKastoryanoWolf2011}; and for Bell-diagonal operators the best separable sandwich has an explicit formula, which the contraction bound turns into $g(r)$. Depolarizing channels attain $g(r)$, so the coefficient is optimal for a single channel.

Tensoring the maps for all $j\neq i$ costs the product $G_i$; applying the comparison to the complement $I-M$ as well produces the denominator $1+(G_i-1)\delta$, the same binary idea as for restricted observers. When every $r_j\leq2$ the comparison is an equality and the classical conditioning argument applies verbatim. The two halves of the paper thus use one idea from two ends: for restricted observers the event is made separable while the channels stay intact, and for global observers the channels are made measure-and-prepare while the event stays arbitrary.

\subsubsection{A Worked Example}

Return to two copies of $\Dep_{1/5}$, with standalone factor $r=9$. By (ii), $\Delta^{\mathrm{PPT}}(9)=0$. The global witness uses $|\phi^+\rangle$, the channel $\Phi(X)=K_0XK_0^\dagger+K_1XK_1^\dagger$ on the first qubit with $K_0=\operatorname{diag}(1,-3/10)$ and $K_1=(\sqrt{91}/10)|0\rangle\langle1|$, and the event $|m\rangle\langle m|$ with $|m\rangle=(|00\rangle+3|11\rangle)/\sqrt{10}$, tuned to detect the coherence that $\Phi$ damps and flips in sign. The event probabilities are $301/500$ and $153/2500$, so the deficit at $\gamma=9$ is $32/625$; the event is not PPT, and for the upper bound $g(9)=17/3$ gives $\gamma'=51$. Hence
\[
9<\frac{1505}{153}\leq e^{\varepsilon^*(\Dep_{1/5}^{\otimes2})}\leq51.
\]
For general $p$ the same construction beats the standalone factor whenever $p\lesssim0.304$, while (iii) gives the maximum rule for $p\geq2/3$ (\cref{subsec:depolarizing-benchmark}).

\subsubsection{The Endpoint \texorpdfstring{$\gamma=1$}{gamma = 1}}

At $\gamma=1$ the deficit $\Tr[B(\rho-\sigma)]$ is a difference of two expectations, and its supremum over neighbors at register $i$ is the dual seminorm of $\|\cdot\|_{\mathrm{LO}}$ evaluated at $B$; the profile is this seminorm maximized over pullbacks of events. The contraction of \cref{thm:intro-transport}(i) is the maximum-rule mechanism once more. Given $\rho\sim_i\sigma$, apply the unchanged channels first; the pair stays neighboring at register $i$, and its difference is traceless on that register. On such differences a qubit channel acts, by a singular value decomposition of its Bloch matrix, as $\|\Theta_i\|$ times a signed average of unitary conjugations, each of which maps neighboring pairs to neighboring pairs. The dual seminorm therefore contracts by $\|\Theta_i\|$, and a pair of orthogonal states at register $i$ shows that nothing better is possible. Part (iii) rests on the observation that the three reductions behind \cref{thm:intro-informal}(i) never use that $B$ is a pullback: compression uses only that the deficit is linear in the input pair, and the other two steps hold for any Hermitian operator. Beyond two qubits the compression is essential, and the witness of part (iv) is exactly an observable on which the uncompressed relaxation overestimates the dual seminorm.

\subsection{Related Work}
\label{subsec:intro-related}

\paragraph{Classical composition and neighboring relations.} Parallel composition is folklore in classical differential privacy and was made a design primitive by McSherry's PINQ~\cite{McSherry2009}; most of the composition literature concerns the sequential case, where privacy losses accumulate, and has produced increasingly tight accountants~\cite{DworkRothblumVadhan2010,KairouzOhViswanath2015,AbadiEtAl2016,Mironov2017,DongRothSu2022}. Privacy profiles, which we use throughout, were introduced to state such guarantees for all $\varepsilon$ at once~\cite{BalleBartheGaboardi2018}. In the quantum setting, existing notions differ mainly in their neighboring relation: trace-distance adjacency~\cite{ZhouYing2017,GuanFangHuangYing2023}, the all-pairs relation of QLDP~\cite{AngrisaniKashefi2025,GuanOptimalQLDP2025}, and frameworks that let the user specify protected pairs~\cite{AngrisaniDoostiKashefi2023,NuradhaGoldfeldWilde2024}. As explained above, a relation that bounds the \emph{size} of a change cannot express that a change is confined to one \emph{location}, and only the latter supports the block structure behind parallel composition; the relation with this structure is local-operation adjacency~\cite{AaronsonRothblum2019}.

\paragraph{Composition, restricted measurements, and data hiding.} Existing quantum composition results differ from ours mainly in the pairs of inputs they protect. Hirche, Rouz\'e, and Stilck Fran\c{c}a~\cite{HircheRouzeFranca2023} treat product inputs in which every factor may change, and their parameters add; Guan et al.~\cite{GuanFangHuangYing2023} bound composition under trace-distance neighbors; Alabi and Nuradha~\cite{AlabiNuradha2026} show that composition can fail completely without a product-input assumption, and build a quantum moments accountant for it; Bhalerao, Nuradha, and Leditzky~\cite{BhaleraoNuradhaLeditzky2026} prove that QLDP channels on dimension $d$ with $\varepsilon\leq\log(d/(d-1))$ break entanglement and derive composition bounds in that regime; and Wang, Sadeghi, and Shi~\cite{WangSadeghiShi2026} show that entanglement in the input can improve QLDP against local measurements. Restricted measurements enter privacy through the hierarchy of Matthews, Wehner, and Winter~\cite{MatthewsWehnerWinter2009} and the measured hockey-stick divergences of Nuradha, Singh, and Wilde~\cite{NuradhaSinghWilde2025}. These works quantify what a restricted observer sees on given states, whereas we ask how such a view composes. The gap between restricted and global observers has a precursor in quantum data hiding~\cite{DiVincenzoLeungTerhal2002,MatthewsWehnerWinter2009}; both phenomena come from correlations across sites that only a joint measurement can read.

\paragraph{Analytic tools, and our contribution.} Existing analyses are information-theoretic or spectral, through the quantum hockey-stick divergence~\cite{HircheRouzeFranca2023} or the extreme eigenvalues of pulled-back effects~\cite{GuanFangHuangYing2023}, of which our single-register formula~\eqref{eq:standalone-factor} is the all-pairs case. Since the multipartite deficit depends on how an effect correlates the changed register with the rest, our tools are operator-theoretic: an equal-marginal SDP with dual certificates, lossless compression, and completely positive sandwiches built from local filtering~\cite{VerstraeteDehaeneDeMoor2003} and Hilbert's projective metric~\cite{ReebKastoryanoWolf2011}. A channel is entanglement breaking exactly when it is measure-and-prepare~\cite{HorodeckiShorRuskai2003}, and our sandwich lemma measures, in the completely positive order, how far a private qubit channel is from this form. Against this background, we develop the first composition theory for local-operation adjacency, the relation that mirrors classical single-record adjacency: an exact characterization of the profile by small SDPs with checkable certificates, complementing the violation search of earlier verification algorithms; the survival of the classical maximum rule for every observer up to PPT, for arbitrary entangled inputs and without privacy assumptions; and, against unrestricted observers, a strict violation together with a bound by the explicit factor $G_i$ that recovers the maximum rule when the unchanged channels are entanglement breaking.

\paragraph{Quantum optimal transport.} The quantum Wasserstein distance of order one of De Palma et al.~\cite{DePalmaMarvianTrevisanLloyd2021} was introduced as a distance on many-qubit states that, unlike the trace distance, is sensitive to how many qubits differ; its contraction under noise was bounded there for depolarizing-type and strongly damping channels, and more recently through quantum Doeblin coefficients~\cite{GeorgeHircheNuradhaWilde2026}. Contraction of this kind is what makes noisy circuits forget their input, a mechanism behind the absence of barren plateaus~\cite{MeleEtAl2026} and the efficiency of tensor-network simulation~\cite{ShaoZhaoChengLiu2026}. The variant norm generated by local channels appears in~\cite{DePalmaMarvianTrevisanLloyd2021} only through its equivalence with the original. Our results determine the contraction of both norms exactly for all qubit noise, show where the two norms agree and where they separate, and identify the second one as the $\gamma=1$ face of quantum differential privacy.

\subsection{Discussion}
\label{subsec:intro-discussion}

Under local-operation adjacency, quantum parallel composition depends on what the observer can measure. Restricted observers, up to PPT, see the classical maximum rule exactly, for every entangled input; global observers can exceed it, already for two depolarizing qubits, but only by an amount controlled by the pure-privacy factors of the unchanged channels, and not at all once these factors are at most two. For a designer: if only classical information leaves each node, the components are certified one at a time; if an adversary may gather the outputs, the factor $G_i$ must be budgeted, or the noise strong enough to break entanglement. At the endpoint $\gamma=1$ the picture simplifies and connects to optimal transport: every observer sees the maximum rule, and the tools of the paper determine exactly how local qubit noise contracts the transport norms.

The qubit restriction is structural rather than technical, resting on the Schmidt decomposition, the four-dimensional counting argument, and the fact that PPT implies separability on $\mathbb C^2\otimes\mathbb C^2$ and $\mathbb C^2\otimes\mathbb C^3$ but not beyond; some statements extend (\cref{tab:restricted-extensions,rem:changed-channel-dimension}), but general dimensions will need new ideas. Open problems include the threshold in $r_j$ for global observers, global composition when the unchanged channels are only approximately private and not entanglement breaking (\cref{rem:eb-unchanged} settles the entanglement-breaking case), the case beyond qubits, adaptive composition, and the exact contraction of the transport norms for registers larger than a qubit, where \cref{thm:intro-transport}(iv) shows that no product of one-site factors can describe it.

\section{Model and Preliminaries}
\label{sec:preliminaries}

This section fixes the model: local-operation neighbors, the classes of observers, and privacy profiles. It then records the single-channel facts used throughout and states the parallel-composition question. The last subsection checks that the model reduces to classical differential privacy when the channels are classical.

\subsection{Notation and Local-Operation Neighbors}
\label{subsec:neighbors}

All Hilbert spaces are finite-dimensional and logarithms are natural; we follow standard notation~\cite{Watrous2018}. We write $[n]=\{1,\ldots,n\}$, $\mathcal L(\mathcal H)$ and $\mathcal D(\mathcal H)$ for the linear operators and density operators on $\mathcal H$, and $\mathcal M_d\coloneqq\mathcal L(\mathbb C^d)$. For Hermitian operators, $A\preceq B$ means that $B-A$ is positive semidefinite (all its eigenvalues are nonnegative), so $0\preceq M$ says that $M$ is positive semidefinite and $M\preceq I$ that every eigenvalue of $M$ is at most one. An \emph{effect} is an operator $M$ with $0\preceq M\preceq I$; equivalently, $0\leq\Tr(M\omega)\leq1$ for every state $\omega$. A \emph{channel} $\mathcal A:\mathcal L(\mathcal H)\to\mathcal L(\mathcal K)$ is a completely positive trace-preserving (CPTP) map. Its adjoint $\mathcal A^\dagger$ is completely positive and unital, and $\Tr[M\mathcal A(\rho)]=\Tr[\mathcal A^\dagger(M)\rho]$. For an output effect $M$, we call $\mathcal A^\dagger(M)$ its \emph{pullback}.

Inputs consist of $n$ \emph{registers}, $\mathcal H=\bigotimes_{i=1}^n\mathcal H_i$. We write $\mathcal H_{\bar i}=\bigotimes_{j\neq i}\mathcal H_j$ for the complement of register $i$ and $\id_{\bar i}$ for the identity channel on it. Input states may be arbitrarily entangled across registers, and the observer has no access to an unprocessed reference system.

\begin{definition}[Local-operation neighbors~\cite{AaronsonRothblum2019}]
\label{def:local-neighbors}
States $\rho,\sigma\in\mathcal D(\mathcal H)$ are \emph{neighboring at register $i$}, written $\rho\sim_i\sigma$, if $\sigma=(\Phi\otimes\id_{\bar i})(\rho)$ or $\rho=(\Phi\otimes\id_{\bar i})(\sigma)$ for some channel $\Phi$ on $\mathcal L(\mathcal H_i)$.
\end{definition}

The relation is symmetric, and the local operation may change the correlations between register $i$ and its complement. Neighbors satisfy $\Tr_i\rho=\Tr_i\sigma$, but equal marginals on the complement do not imply neighboring; \cref{sec:characterization} addresses this gap. With a single register, every pair of states is neighboring (via the replacement channel $X\mapsto\Tr(X)\sigma$), and the model reduces to quantum local differential privacy. With classical data and classical channels it reduces to classical differential privacy (\cref{subsec:classical-reduction}).

\subsection{Measurement Classes}
\label{subsec:measurement-classes}

Following~\cite{MatthewsWehnerWinter2009}, we consider the measurement classes Product (local POVMs with classical postprocessing), LOCC (local operations and classical communication), SEP (separable effects), PPT (positive partial transpose), and ALL (arbitrary POVMs). An \emph{event} of a POVM $\{M_z\}_{z\in\Omega}$ is an effect $\sum_{z\in S}M_z$ with $S\subseteq\Omega$, and $\mathsf E(\mathsf M)$ is the set of events of POVMs in a class $\mathsf M$. It contains $0$ and $I$ and is closed under complements.

The output has one subsystem per register, $\mathcal K=\bigotimes_{i=1}^n\mathcal K_i$, and we call these output \emph{sites}. For PPT measurements, we require the PPT condition only across single-site cuts. Writing $T_i$ for partial transposition on site $i$,
\[
\mathsf E_{\mathrm{PPT}}^{(i)}=\{M:0\preceq M\preceq I,\ 0\preceq M^{T_i}\preceq I\},
\qquad
\mathsf E_{\mathrm{PPT}}=\bigcap_{i=1}^n\mathsf E_{\mathrm{PPT}}^{(i)}.
\]
This is a weaker requirement than PPT across every bipartition, so it gives the observer \emph{more} power; our upper bounds need only the cut of the changed register. Thus
\[
\mathsf E_{\mathrm{Product}}\subseteq\mathsf E_{\mathrm{LOCC}}\subseteq\mathsf E_{\mathrm{SEP}}\subseteq\mathsf E_{\mathrm{PPT}}\subseteq\mathsf E_{\mathrm{PPT}}^{(i)}\subseteq\mathsf E_{\mathrm{ALL}}.
\]
We write $\mathsf{PPT}^{(i)}$ for the class with events $\mathsf E_{\mathrm{PPT}}^{(i)}$.

\subsection{Privacy and Privacy Profiles}
\label{subsec:privacy-profiles}

\begin{definition}[Quantum differential privacy]
\label{def:local-qdp}
A channel $\mathcal A$ is $(\varepsilon,\delta)$-QDP \emph{against} $\mathsf M$ if for all $i\in[n]$, all $\rho\sim_i\sigma$, and all $M\in\mathsf E(\mathsf M)$,
\[
\Tr[M\mathcal A(\rho)]\leq e^\varepsilon\Tr[M\mathcal A(\sigma)]+\delta.
\]
It is $(\varepsilon,\delta)$-QDP \emph{at register $i$} if this holds for that $i$. Privacy with $\delta=0$ is called \emph{pure}.
\end{definition}

For fixed $\varepsilon$, the smallest admissible $\delta$ is a function of $\gamma=e^\varepsilon$, which we take as the basic object.

\begin{definition}[Privacy profile]
\label{def:privacy-profile}
For $\gamma\geq1$, the \emph{profile at register $i$} and the \emph{privacy profile} of $\mathcal A$ against $\mathsf M$ are
\[
\Delta_{\mathcal A,i}^{\mathsf M}(\gamma)\coloneqq\sup_{\rho\sim_i\sigma}\ \sup_{M\in\mathsf E(\mathsf M)}\Tr[M(\mathcal A(\rho)-\gamma\mathcal A(\sigma))],
\qquad
\Delta_{\mathcal A}^{\mathsf M}(\gamma)\coloneqq\max_{i\in[n]}\Delta_{\mathcal A,i}^{\mathsf M}(\gamma).
\]
\end{definition}

By definition, $\mathcal A$ is $(\varepsilon,\delta)$-QDP against $\mathsf M$ if and only if $\Delta_{\mathcal A}^{\mathsf M}(e^\varepsilon)\leq\delta$, and likewise at a single register. The inner supremum is the measured hockey-stick divergence~\cite{NuradhaSinghWilde2025}; for $\mathsf M=\mathrm{ALL}$ it equals $\Tr[(\mathcal A(\rho)-\gamma\mathcal A(\sigma))_+]$. The profile is nonincreasing in $\gamma$ and nondecreasing in the measurement class. We write $\varepsilon^*_{\mathsf M}(\mathcal A)$ for the smallest pure-privacy parameter, and drop $\mathsf M$ when $\mathsf M=\mathrm{ALL}$.

\subsection{Standalone Channels}
\label{subsec:standalone}

For a channel with a single register, every pair of inputs is neighboring. The extreme values of $\Tr[\mathcal A^\dagger(M)\rho]$ over states are then the extreme eigenvalues of the pullback, so
\begin{equation}
\Delta_{\mathcal A}^{\mathrm{ALL}}(\gamma)=\sup_{0\preceq M\preceq I}\bigl[\lambda_{\max}(\mathcal A^\dagger(M))-\gamma\lambda_{\min}(\mathcal A^\dagger(M))\bigr].
\label{eq:standalone-profile}
\end{equation}
The \emph{pure-privacy factor} $r(\mathcal A)\coloneqq e^{\varepsilon^*(\mathcal A)}$ is the smallest $\gamma$ with $\Delta_{\mathcal A}^{\mathrm{ALL}}(\gamma)=0$. Against unrestricted measurements, pure privacy is the operator inequality $\mathcal A(\rho)\preceq\gamma\mathcal A(\sigma)$, because the unrestricted deficit $\Tr[(\mathcal A(\rho)-\gamma\mathcal A(\sigma))_+]$ vanishes exactly when $\mathcal A(\rho)-\gamma\mathcal A(\sigma)\preceq0$. Rank-one events therefore suffice to determine it:
\begin{equation}
r(\mathcal A)=\sup_{\|w\|=1,\ B_w\neq0}\frac{\lambda_{\max}(B_w)}{\lambda_{\min}(B_w)},\qquad B_w\coloneqq\mathcal A^\dagger(|w\rangle\langle w|),
\label{eq:standalone-factor}
\end{equation}
where a nonzero singular $B_w$ contributes $+\infty$. This is the all-pairs case of the spectral criterion of~\cite{GuanFangHuangYing2023}. Approximate privacy is different: when $\delta>0$ an optimal event may have higher rank (\cref{rem:depol-high-rank}), which is why our characterization keeps the full class of events.

\subsection{The Parallel-Composition Question}
\label{subsec:parallel-composition}

We consider tensor products $\mathcal A=\bigotimes_{j=1}^n\mathcal A_j$ of channels acting on arbitrary, possibly entangled, inputs. For each component, write
\[
\Delta_j(\gamma)\coloneqq\Delta_{\mathcal A_j}^{\mathrm{ALL}}(\gamma),\qquad r_j\coloneqq r(\mathcal A_j)
\]
for its standalone profile and pure-privacy factor. A product input that changes only register $i$, measured only at site $i$, shows that for every measurement class $\mathsf M$,
\begin{equation}
\Delta_{\mathcal A,i}^{\mathsf M}(\gamma)\geq\Delta_i(\gamma),
\qquad\text{hence}\qquad
\Delta_{\mathcal A}^{\mathsf M}(\gamma)\geq\max_{i\in[n]}\Delta_i(\gamma).
\label{eq:max-lower-bound}
\end{equation}
We say that $\mathcal A$ obeys the \emph{maximum rule} against $\mathsf M$ if equality holds for all $\gamma\geq1$. Except in \cref{subsec:classical-reduction} \rev{and where stated otherwise (\cref{subsec:restricted-extensions,rem:changed-channel-dimension,rem:eb-unchanged})}, every component is a qubit channel, $\mathcal A_j:\mathcal M_2\to\mathcal M_2$. The rest of the paper asks when the maximum rule holds, and how large the gap can be otherwise. \Cref{sec:characterization} computes the profile at one register, \cref{sec:restricted} proves the maximum rule for restricted observers, and \cref{sec:global} treats unrestricted observers.

\subsection{Consistency with the Classical Model}
\label{subsec:classical-reduction}

Local-operation adjacency extends classical single-record adjacency, and the extension is conservative: classical mechanisms acting on classical data have exactly their classical profiles, whatever the observer and whatever the input. We record this as a consistency check. In this subsection the registers may have any finite dimension. Suppose each register $\mathcal H_j$ has a fixed orthonormal basis $\{|x\rangle:x\in\mathcal X_j\}$ indexed by the possible records, and each channel is \emph{classical}: it measures its register in this basis and outputs a sample of a randomized algorithm $P_j$,
\begin{equation}
\mathcal A_j(\omega)=\sum_{x\in\mathcal X_j}\langle x|\omega|x\rangle\sum_{y\in\mathcal Y_j}P_j(y\mid x)\,|y\rangle\langle y|.
\label{eq:classical-channel}
\end{equation}
Let $\Delta^{\mathrm{cl}}_{P_j}(\gamma)\coloneqq\sup_{x,x'\in\mathcal X_j}\sup_{S\subseteq\mathcal Y_j}\bigl(P_j(S\mid x)-\gamma P_j(S\mid x')\bigr)$ be the classical profile~\eqref{eq:intro-profile} of $P_j$ under replacement of its record.

\begin{proposition}[Classical reduction]
\label{prop:classical-reduction}
If every $\mathcal A_j$ has the form~\eqref{eq:classical-channel}, then for every measurement class $\mathsf M$, every $i\in[n]$, and every $\gamma\geq1$,
\[
\Delta^{\mathsf M}_{\mathcal A,i}(\gamma)=\Delta_i(\gamma)=\Delta^{\mathrm{cl}}_{P_i}(\gamma),
\]
with arbitrary, possibly entangled, inputs. In particular, $\mathcal A$ obeys the maximum rule against all measurements, and its profile is that of the classical mechanism $(P_1,\ldots,P_n)$ under replacement of one record.
\end{proposition}

\begin{proof}
Every output of $\mathcal A$ is diagonal in the product basis $\{|y_1\cdots y_n\rangle\}$, so an arbitrary effect $M$ has the same outcome probabilities as its diagonal part $e(y)=\langle y|M|y\rangle\in[0,1]$. This diagonal effect is realized by measuring every site in its basis and accepting with probability $e(y)$, a Product measurement. Hence all classes have the same profile, and it suffices to bound it for ALL. An input state $\rho$ enters only through its distribution $\pi(x)=\langle x|\rho|x\rangle$ on $\mathcal X_1\times\cdots\times\mathcal X_n$. As in~\eqref{eq:intro-classical-proof}, split each record tuple as $(x_i,u)$ and each output as $(y_i,v)$, where $u$ collects the records other than the $i$th and $v$ the outputs of the other algorithms, and write $P_{\mathrm{oth}}(v\mid u)$ for the product of the other algorithms. Let $\rho\sim_i\sigma$ with distributions $\pi$ and $\pi'$. Both have the same marginal $\pi(u)$ on the other records, because $\Tr_i\rho=\Tr_i\sigma$. Writing $\pi(\cdot\mid u)$ and $\pi'(\cdot\mid u)$ for the conditional distributions of the $i$th record, and $P_i(y_i\mid\mu)=\sum_{x_i}\mu(x_i)P_i(y_i\mid x_i)$, the deficit of $e$ equals
\[
\sum_{u}\pi(u)\sum_{v}P_{\mathrm{oth}}(v\mid u)\sum_{y_i}e(y_i,v)\Bigl(P_i\bigl(y_i\bigm|\pi(\cdot\mid u)\bigr)-\gamma P_i\bigl(y_i\bigm|\pi'(\cdot\mid u)\bigr)\Bigr).
\]
The weights $\pi(u)P_{\mathrm{oth}}(v\mid u)$ sum to one and play the role of $P(z)$ in~\eqref{eq:intro-classical-proof}. Each inner sum is a deficit of $P_i$ on a pair of input distributions; it is linear in each distribution separately, so its supremum is attained at point masses and is at most $\Delta^{\mathrm{cl}}_{P_i}(\gamma)$. The same argument with $n=1$ shows $\Delta_i=\Delta^{\mathrm{cl}}_{P_i}$, and~\eqref{eq:max-lower-bound} gives the reverse inequality.
\end{proof}

New phenomena can therefore arise only from coherence: entangled inputs, channels that do not measure their inputs, and measurements that read correlations across registers.

\section{Exact Characterization of the Profile}
\label{sec:characterization}

Fix a register $i$ with $\dim\mathcal H_i=2$, a factor $\gamma\geq1$, and a measurement class $\mathsf M$. The channel $\mathcal A$ is arbitrary, and the complement $\mathcal H_{\bar i}$ and the output may have any finite dimension. This section reduces $\Delta_{\mathcal A,i}^{\mathsf M}(\gamma)$ to semidefinite programs of dimension at most four. We first relax local reachability to equality of marginals and dualize (\cref{subsec:equal-marginal-relaxation}), then show that the relaxation is exact after compression (\cref{subsec:three-reductions}), and finally state the characterization and its certificates (\cref{subsec:profile-theorem}).

\subsection{An Equal-Marginal Relaxation}
\label{subsec:equal-marginal-relaxation}

For an event $M$ with pullback $B=\mathcal A^\dagger(M)$, the deficit $\Tr[M(\mathcal A(\rho)-\gamma\mathcal A(\sigma))]$ equals $\Tr[B(\rho-\gamma\sigma)]$. For fixed $M$, we must therefore maximize a linear functional over neighboring pairs. Replacing local reachability by the necessary condition $\Tr_i\rho=\Tr_i\sigma$ gives a convex problem. For a Hermitian operator $B$ on $\mathbb C^2\otimes\mathcal R$, define
\[
L_{\gamma,i}(B)\coloneqq\max\bigl\{\Tr[B(\rho-\gamma\sigma)]:\ \rho,\sigma\in\mathcal D(\mathbb C^2\otimes\mathcal R),\ \Tr_i\rho=\Tr_i\sigma\bigr\}.
\]
The feasible set is compact and convex, so the maximum is attained.

\begin{lemma}[Equal-marginal duality]
\label{lem:equal-marginal-duality}
For Hermitian $B$ on $\mathbb C^2\otimes\mathcal R$ and $\gamma\geq1$,
\[
L_{\gamma,i}(B)=\min\bigl\{\delta\in\mathbb R:\ B\preceq I_i\otimes Z\preceq\gamma B+\delta I\ \text{for some Hermitian $Z$ on $\mathcal R$}\bigr\},
\]
and the minimum is attained.
\end{lemma}

\begin{proof}
Write the primal with positive semidefinite variables $\rho,\sigma$ subject to $\Tr_i\rho=\Tr_i\sigma$ and $\Tr\sigma=1$; the first constraint implies $\Tr\rho=1$. With a Hermitian multiplier $Z$ for the marginal constraint and a real multiplier $\delta$ for normalization, the Lagrangian is
\[
\delta+\Tr[(B-I_i\otimes Z)\rho]+\Tr[(I_i\otimes Z-\gamma B-\delta I)\sigma].
\]
Its supremum over $\rho,\sigma\succeq0$ is finite exactly when $B\preceq I_i\otimes Z\preceq\gamma B+\delta I$, and then it equals $\delta$. The primal is strictly feasible (take both states maximally mixed), and the dual is feasible (take $Z$ a large multiple of $I$, then $\delta$ large). Slater's condition gives strong duality and dual attainment.
\end{proof}

The dual has a direct privacy meaning. If $B\preceq I_i\otimes Z\preceq\gamma B+\delta I$, then for every pair with $\Tr_i\rho=\Tr_i\sigma$,
\[
\Tr[B\rho]\leq\Tr[(I_i\otimes Z)\rho]=\Tr[(I_i\otimes Z)\sigma]\leq\gamma\Tr[B\sigma]+\delta,
\]
so $Z$, an operator on the complement alone, certifies the privacy inequality. On the full input space this certificate may be strictly stronger than necessary, because equal marginals do not imply local reachability. We show that the gap disappears after a lossless compression.

\subsection{Three Reductions}
\label{subsec:three-reductions}

For a subspace $S\subseteq\mathcal H_{\bar i}$ of dimension $s$, let $V_S:\mathbb C^s\to\mathcal H_{\bar i}$ be an isometry onto $S$, and define the \emph{compressed pullback}
\[
B_{M,S}\coloneqq(I_i\otimes V_S^\dagger)\,\mathcal A^\dagger(M)\,(I_i\otimes V_S),
\]
an operator on $\mathbb C^2\otimes\mathbb C^s$. Three reductions show that the relaxation is exact on such compressed spaces. Compression lowers the dimension of the unchanged side to at most two (\cref{lem:two-dimensional-reduction}); on the compressed space, an extreme optimal pair has a pure member (\cref{lem:pure-member-optimality}); and a pure member makes equal marginals equivalent to local reachability (\cref{lem:pure-source-reachability}). The qubit assumption enters in the first two steps: it bounds the Schmidt rank of a pure source, and on a small compressed space it forces an optimal pair with a pure member.

\begin{lemma}[Compression]
\label{lem:two-dimensional-reduction}
For every event $M$, the supremum of $\Tr[B(\rho-\gamma\sigma)]$ over $\rho\sim_i\sigma$ is unchanged if the pairs are restricted to be supported on $\mathcal H_i\otimes S$ for some $S\subseteq\mathcal H_{\bar i}$ with $\dim S\leq2$.
\end{lemma}

\begin{proof}
Write $\sigma=(\Phi\otimes\id_{\bar i})(\rho)$; the other case is symmetric. For fixed $\Phi$, both $\Tr[B(\rho-\gamma\sigma)]$ and $\Tr[B(\sigma-\gamma\rho)]$ are linear in $\rho$. Decomposing $\rho$ into pure states and applying $\Phi$ to each term, some pure source does at least as well. A pure state $|\psi\rangle$ has Schmidt rank at most two across $i:\bar i$, so $|\psi\rangle\in\mathcal H_i\otimes S$ for some $S$ with $\dim S\leq2$. A channel on register $i$ does not enlarge the support on the complement, so $\sigma$ is supported on $\mathcal H_i\otimes S$ as well.
\end{proof}

\begin{lemma}[Pure member]
\label{lem:pure-member-optimality}
If $\dim\mathcal R\leq2$, then for every Hermitian $B$ on $\mathbb C^2\otimes\mathcal R$ the program $L_{\gamma,i}(B)$ has an optimal pair in which $\rho$ or $\sigma$ is pure.
\end{lemma}

\begin{proof}
Take an optimal pair $(\rho,\sigma)$ that is an extreme point of the feasible set, and let $\ell_\rho,\ell_\sigma$ be the ranks. A Hermitian perturbation $(H_\rho,H_\sigma)$ preserves positivity in both directions for small multiples if and only if $H_\rho$ and $H_\sigma$ are supported in the supports of $\rho$ and $\sigma$, which gives a real space of dimension $\ell_\rho^2+\ell_\sigma^2$. Feasibility imposes $\Tr_iH_\rho=\Tr_iH_\sigma$, at most $(\dim\mathcal R)^2\leq4$ real constraints, and $\Tr H_\sigma=0$, one more. If $\ell_\rho^2+\ell_\sigma^2>5$, a nonzero feasible perturbation exists and $(\rho,\sigma)$ is the midpoint of two feasible pairs, contradicting extremality. Two mixed states would give $\ell_\rho^2+\ell_\sigma^2\geq8$.
\end{proof}

\begin{lemma}[Reachability from a pure state]
\label{lem:pure-source-reachability}
Let $\rho,\sigma$ be states on $\mathcal H_i\otimes\mathcal R$ with $\rho$ pure and $\Tr_i\rho=\Tr_i\sigma$. Then $\sigma=(\Phi\otimes\id_{\mathcal R})(\rho)$ for some channel $\Phi$ on register $i$.
\end{lemma}

\begin{proof}
Both $\rho=|\psi\rangle\langle\psi|$ and a purification $|\Omega\rangle\in\mathcal H_i\otimes\mathcal R\otimes E$ of $\sigma$ purify the common marginal on $\mathcal R$. By uniqueness of purifications, $|\Omega\rangle=(V\otimes I_{\mathcal R})|\psi\rangle$ for an isometry $V:\mathcal H_i\to\mathcal H_i\otimes E$, and $\Phi(X)\coloneqq\Tr_E(VXV^\dagger)$ is the required channel.
\end{proof}

\subsection{The Characterization}
\label{subsec:profile-theorem}

We can now state the characterization. The outer supremum runs over the events of the class, which in general form an infinite set; the inner maximum runs over two-dimensional subspaces, a compact set, and is attained.

\begin{theorem}[Exact semidefinite characterization]
\label{thm:exact-compressed-profile}
Let $\mathcal A$ be any channel whose register $i$ is a qubit. For every $\gamma\geq1$ and every measurement class $\mathsf M$,
\[
\Delta_{\mathcal A,i}^{\mathsf M}(\gamma)=\sup_{M\in\mathsf E(\mathsf M)}\ \max_{S\subseteq\mathcal H_{\bar i},\ 1\leq\dim S\leq2}L_{\gamma,i}(B_{M,S}).
\]
\end{theorem}

\begin{proof}
Fix $M$. By \cref{lem:two-dimensional-reduction}, it suffices to consider pairs supported on $\mathcal H_i\otimes S$ with $\dim S\leq2$. These pairs have equal marginals on the complement, so their deficits are at most $L_{\gamma,i}(B_{M,S})$. Conversely, by \cref{lem:pure-member-optimality,lem:pure-source-reachability}, $L_{\gamma,i}(B_{M,S})$ is attained by a pair that is neighboring at register $i$, and embedding it through $I_i\otimes V_S$ preserves both the neighboring relation and the deficit. The maximum over $S$ is attained because $L_{\gamma,i}(B_{M,S})$ is continuous in $S$, which ranges over a compact set.
\end{proof}

Applying \cref{lem:equal-marginal-duality} to each program gives explicit certificates.

\begin{corollary}[Privacy certificates]
\label{cor:privacy-certificates}
$\mathcal A$ is $(\log\gamma,\delta)$-QDP against $\mathsf M$ at register $i$ if and only if, for every $M\in\mathsf E(\mathsf M)$ and every $S\subseteq\mathcal H_{\bar i}$ with $1\leq\dim S\leq2$, there is a Hermitian $Z_{M,S}$ on $\mathbb C^{\dim S}$ with
\[
B_{M,S}\preceq I_i\otimes Z_{M,S}\preceq\gamma B_{M,S}+\delta I.
\]
\end{corollary}

Each program has dimension at most four, however large the complement is. The characterization is still variational, since the optimization over events and subspaces lies outside the SDP. The restriction $\dim S\leq2$ is essential: on larger complement spaces the rank count in \cref{lem:pure-member-optimality} no longer forces a pure member, and the equal-marginal relaxation is not exact on the full input space\rev{; \cref{lem:transport-witness} gives an explicit example with a qubit at register $i$ and a qutrit complement}. Setting $\delta=0$ in \cref{cor:privacy-certificates} gives the corresponding criterion for pure privacy: $\mathcal A$ is pure $\log\gamma$-QDP against $\mathsf M$ at register $i$ if and only if every compressed pullback admits a Hermitian $Z_{M,S}$ with $B_{M,S}\preceq I_i\otimes Z_{M,S}\preceq\gamma B_{M,S}$.

\section{Maximum Rule under Restricted Measurements}
\label{sec:restricted}

Let $\mathcal A=\bigotimes_{j=1}^n\mathcal A_j$ with qubit channels $\mathcal A_j$, acting on arbitrary, possibly entangled, inputs. Recall the class $\mathsf{PPT}^{(i)}$ from \cref{subsec:measurement-classes}: an event and its complement are PPT across the cut between site $i$ and the other sites, with no condition on other cuts.

\begin{theorem}[Maximum rule under restricted measurements]
\label{thm:restricted-maximum}
For every $i\in[n]$ and $\gamma\geq1$,
\begin{equation}\label{eq:ppt-maximum-sitewise}
\Delta_{\mathcal A,i}^{\mathsf{PPT}^{(i)}}(\gamma)=\Delta_i(\gamma).
\end{equation}
Consequently, $\mathcal A$ obeys the maximum rule against Product, LOCC, SEP, and PPT measurements:
\begin{equation}\label{eq:restricted-maximum-profile}
\Delta_{\mathcal A}^{\mathsf M}(\gamma)=\max_{i\in[n]}\Delta_i(\gamma)\qquad(\mathsf M\in\{\mathrm{Product},\mathrm{LOCC},\mathrm{SEP},\mathrm{PPT}\}).
\end{equation}
\end{theorem}

No high-privacy assumption is needed, and the inputs are arbitrary. The theorem concerns worst-case profiles; it does not claim that the four classes are equally powerful on every fixed pair of states.

The proof has two parts. By \cref{thm:exact-compressed-profile}, it suffices to bound the equal-marginal program on compressed spaces, and there a PPT event becomes separable. A separable event is a sum of product terms, and each term can be bounded by the standalone guarantee of $\mathcal A_i$. The difficulty is that these terms are not normalized, so the termwise bound alone inflates the additive error. \Cref{subsec:binary-separable-bound} resolves this with a bound that uses the event and its complement together, and \cref{subsec:ppt-sdp-proof} completes the proof.

\subsection{Binary Separable Events}
\label{subsec:binary-separable-bound}

A separable effect is a sum of positive product terms, but these terms are not normalized, so applying an approximate-privacy bound to each term would inflate the additive error. For a binary measurement, the complementary effect supplies the missing normalization.

\begin{lemma}[Binary separable-event bound]
\label{lem:binary-separable-event}
Let $\mathcal E:\mathcal L(\mathcal H_A)\to\mathcal M_2$ be a channel, $\mathcal R$ a finite-dimensional space, and $\gamma\geq1$. If $K$ is an effect on $\mathbb C^2\otimes\mathcal R$ such that both $K$ and $I-K$ are separable, then for all $\rho,\sigma\in\mathcal D(\mathcal H_A\otimes\mathcal R)$ with $\Tr_A\rho=\Tr_A\sigma$,
\begin{equation}\label{eq:binary-sep-estimate}
\Tr\bigl[K(\mathcal E\otimes\id_{\mathcal R})(\rho-\gamma\sigma)\bigr]\leq\Delta_{\mathcal E}^{\mathrm{ALL}}(\gamma).
\end{equation}
\end{lemma}

\begin{proof}
Let $\delta=\Delta_{\mathcal E}^{\mathrm{ALL}}(\gamma)$, $\beta=\Tr_A\rho=\Tr_A\sigma$, and $H=(\mathcal E\otimes\id_{\mathcal R})(\rho-\gamma\sigma)$. Write $K=\sum_kN_k\otimes F_k$ with states $N_k$ and $F_k\succeq0$. Weighting both inputs by $F_k$, that is, setting $\rho_k=\Tr_{\mathcal R}[(I\otimes F_k^{1/2})\rho(I\otimes F_k^{1/2})]$ and likewise $\sigma_k$, gives two positive operators with the same trace $t_k=\Tr(F_k\beta)$. Applying the standalone profile to the effect $N_k$ gives $\Tr[N_k\mathcal E(\rho_k-\gamma\sigma_k)]\leq\delta t_k$. Summing over $k$,
\[
\Tr(KH)\leq\delta\mu,\qquad\mu\coloneqq\textstyle\sum_kt_k=\Tr[\beta\,\Tr_{\mathbb C^2}K]\in[0,2],
\]
where $\mu\leq2$ because $K\preceq I$ and the first factor is a qubit. This proves the claim when $\mu\leq1$. Otherwise, decompose $I-K=\sum_\ell\widehat N_\ell\otimes G_\ell$ in the same way; its weights sum to $2-\mu$. Applying the standalone bound to the effects $I-\widehat N_\ell$ and using trace preservation gives $\Tr[(I-K)H]\geq-(\gamma-1+\delta)(2-\mu)$. Since $\Tr H=1-\gamma$,
\[
\Tr(KH)\leq-(\gamma-1)+(\gamma-1+\delta)(2-\mu)\leq\delta\qquad(\mu\geq1).\qedhere
\]
\end{proof}

The lemma uses only that the \emph{output} of $\mathcal E$ is a qubit; its input and $\mathcal R$ are arbitrary.

\subsection{From PPT to Separable by Compression}
\label{subsec:ppt-sdp-proof}

We now prove the theorem. The only property of PPT events that we use is that, after compression to a space of dimension at most four, they are separable.

\begin{proof}[Proof of \cref{thm:restricted-maximum}]
Fix $i$ and let $\delta=\Delta_i(\gamma)$. By \cref{thm:exact-compressed-profile}, it suffices to show $L_{\gamma,i}(B_{M,S})\leq\delta$ for every $M\in\mathsf E_{\mathrm{PPT}}^{(i)}$ and every $S\subseteq\mathcal H_{\bar i}$ with $s=\dim S\leq2$. Pull the event back through the unchanged channels $\mathcal A_{\bar i}=\bigotimes_{j\neq i}\mathcal A_j$ only, and compress:
\[
K_{M,S}\coloneqq(I_i\otimes V_S^\dagger)\,(\id_i\otimes\mathcal A_{\bar i}^\dagger)(M)\,(I_i\otimes V_S).
\]
The adjoint $\mathcal A_{\bar i}^\dagger$ is completely positive and unital, the compression is isometric, and partial transposition at site $i$ commutes with both. Hence $K_{M,S}$ and $I-K_{M,S}$ are PPT on $\mathbb C^2\otimes\mathbb C^s$, and since $s\leq2$ they are separable~\cite{Peres1996,Horodecki1996}. As $B_{M,S}=(\mathcal A_i^\dagger\otimes\id)(K_{M,S})$, \cref{lem:binary-separable-event} with $\mathcal E=\mathcal A_i$ gives $\Tr[B_{M,S}(\rho-\gamma\sigma)]\leq\delta$ for every pair with equal marginals, that is, $L_{\gamma,i}(B_{M,S})\leq\delta$. Together with~\eqref{eq:max-lower-bound}, this proves~\eqref{eq:ppt-maximum-sitewise}. Each class in~\eqref{eq:restricted-maximum-profile} has its events in $\mathsf E_{\mathrm{PPT}}^{(i)}$ and contains the local events used in~\eqref{eq:max-lower-bound}; maximizing over $i$ completes the proof.
\end{proof}

\subsection{Consequences}
\label{subsec:restricted-consequences}

Since the profile determines every privacy guarantee, the theorem yields the classical parameters directly.

\begin{corollary}
\label{cor:restricted-parameters}
If each $\mathcal A_j$ is $(\varepsilon_j,\delta_j)$-QDP, then $\mathcal A$ is $(\max_j\varepsilon_j,\max_j\delta_j)$-QDP against Product, LOCC, SEP, and PPT measurements.
\end{corollary}

The corollary records a single point of the profile. The theorem gives more: for every $\varepsilon$, the smallest $\delta$ for which $\mathcal A$ is $(\varepsilon,\delta)$-QDP against these classes is $\max_j\Delta_j(e^\varepsilon)$.

\subsection{Beyond Qubit Channels}
\label{subsec:restricted-extensions}

Parts of the argument need only a qubit \emph{output} at the changed register. \Cref{tab:restricted-extensions} lists the resulting extensions, which we prove in turn. Throughout, $\mathcal A=\mathcal A_i\otimes\mathcal A_{\bar i}$, where $\mathcal A_{\bar i}$ is an arbitrary channel on the unchanged registers, and $\delta\coloneqq\Delta_i(\gamma)$ is the standalone profile of the changed channel $\mathcal A_i$.

\begin{table}[ht]
\centering
\small
\caption{Extensions of \cref{thm:restricted-maximum} at a changed register $i$. ``Any'' means arbitrary finite dimension.}
\label{tab:restricted-extensions}
\begin{tabular}{@{}lccl@{}}
\toprule
Class & $\dim\mathcal H_i$ & changed output & guarantee \\
\midrule
SEP & any & qubit & full profile \\
$\mathsf{PPT}^{(i)}$ & $\leq3$ & qubit & full profile \\
Product & any & any & full profile \\
SEP & any & any & pure privacy only \\
\bottomrule
\end{tabular}
\end{table}

\paragraph{SEP, changed input of any dimension.}
Let $\mathcal A_i$ have qubit output and arbitrary input dimension. Pulling a separable event back through $\mathcal A_{\bar i}$ preserves separability across $i:\bar i$, and complements of SEP events are SEP events. \Cref{lem:binary-separable-event} therefore applies to every pair with equal marginals, and $\Delta_{\mathcal A,i}^{\mathrm{SEP}}=\Delta_i$.

\paragraph{PPT, changed input of dimension at most three.}
If, in addition, $\dim\mathcal H_i\leq3$, then $\Delta_{\mathcal A,i}^{\mathsf{PPT}^{(i)}}=\Delta_i$. As in \cref{lem:two-dimensional-reduction}, pure sources suffice, and their Schmidt support on the complement now has dimension at most three. The compressed pullback is PPT on $\mathbb C^2\otimes\mathbb C^s$ with $s\leq3$, where PPT implies separability~\cite{Stormer1963,Woronowicz1976,Horodecki1996}, and \cref{lem:binary-separable-event} applies. This argument uses only the pure-source reduction and does not extend \cref{thm:exact-compressed-profile}.

\paragraph{Product measurements, any dimensions.}
For a product POVM, grouping a joint event by the outcomes at the unchanged sites gives a pullback $B=\sum_{z}B_{z}\otimes F_{z}$ with $F_{z}\succeq0$ and $\sum_{z}F_{z}=I_{\bar i}$. By~\eqref{eq:standalone-profile}, $B_{z}\preceq\lambda_{\max}(B_{z})I_i\preceq\gamma B_{z}+\delta I_i$. With $Z\coloneqq\sum_{z}\lambda_{\max}(B_{z})F_{z}$, summing gives $B\preceq I_i\otimes Z\preceq\gamma B+\delta I$, which certifies the bound for all pairs with equal marginals by \rev{the weak-duality chain that follows \cref{lem:equal-marginal-duality}, whose derivation does not use the dimension of register $i$}. Here the outcomes $z$ at the unchanged sites play exactly the role of the outputs $z$ of the other mechanisms in the classical proof~\eqref{eq:intro-classical-proof}.

\paragraph{Pure privacy against SEP, any dimensions.}
If $r_i<\infty$, every $N\succeq0$ satisfies $\mathcal A_i^\dagger(N)\preceq\lambda_{\max}(\mathcal A_i^\dagger(N))I_i\preceq r_i\mathcal A_i^\dagger(N)$. Summing over a product decomposition of a separable event gives a pure-privacy certificate, so $\mathcal A$ is pure $\log r_i$-QDP at register $i$ against SEP. With $\delta>0$ the termwise sum does not preserve the additive error, since the decomposition is unnormalized; this is the difficulty that \cref{lem:binary-separable-event} resolves for a qubit output.

\section{Unrestricted Global Measurements}
\label{sec:global}

We now drop the restriction on the observer. \Cref{subsec:separation} shows that the maximum rule then fails, already for two depolarizing qubits. The rest of the section bounds the loss. \Cref{subsec:measure-prepare-approach} approximates each unchanged channel by a measure-and-prepare map, \cref{subsec:global-composition-bounds} turns this approximation into a composition theorem, \cref{subsec:global-consequences} records its consequences, and \cref{subsec:depolarizing-benchmark,subsec:depol-variational} compare the bounds for the depolarizing family.

\subsection{A Separation}
\label{subsec:separation}

Throughout this section, $\Dep_p(X)=(1-p)X+p\Tr(X)\,I_2/2$, $0<p\leq1$, is the qubit depolarizing channel, and $q\coloneqq1-p$. We first compute its standalone profile.

\begin{lemma}[Standalone profile of the depolarizing channel]
\label{lem:depol-standalone}
For $0<p\leq1$ and $\gamma\geq1$, the standalone profile $\Delta_p(\gamma)\coloneqq\Delta_{\Dep_p}^{\mathrm{ALL}}(\gamma)$ and the pure-privacy factor of $\Dep_p$ are
\begin{equation}
 \Delta_p(\gamma)=\frac{[(2-p)-\gamma p]_+}{2},
 \qquad r\coloneqq e^{\varepsilon^*(\Dep_p)}=\frac{2-p}{p}.
 \label{eq:depol-single}
\end{equation}
\end{lemma}

\begin{proof}
The adjoint of $\Dep_p$ is itself, and the pullback of any rank-one output projection has eigenvalues $1-p/2$ and $p/2$. By~\eqref{eq:standalone-profile}, its largest standalone deficit is $1-p/2-\gamma p/2$. An arbitrary qubit effect is a convex combination of projections, so the empty event and rank-one projections suffice, which gives~\eqref{eq:depol-single}.
\end{proof}

By \cref{thm:restricted-maximum}, the restricted profiles of any number of copies equal the standalone one. For $n\geq1$ and $\mathsf M\in\{\mathrm{Product},\mathrm{LOCC},\mathrm{SEP},\mathrm{PPT}\}$,
\begin{equation}
 \Delta_{\Dep_p^{\otimes n}}^{\mathsf M}(\gamma)=\Delta_p(\gamma),
 \qquad \varepsilon_{\mathsf M}^*(\Dep_p^{\otimes n})=\log r,
 \label{eq:local-depol-restricted}
\end{equation}
for arbitrary entangled inputs and local-operation changes at any one register. Global observers can do better.

\begin{proposition}[Separation of PPT and global observers]
\label{prop:depol-separation}
For every $n\geq2$,
\begin{equation}
\Delta_{\Dep_{1/5}^{\otimes n}}^{\mathrm{ALL}}(9)\geq\frac{32}{625}>0=\Delta_{\Dep_{1/5}^{\otimes n}}^{\mathrm{PPT}}(9).
\label{eq:depol-gap}
\end{equation}
\end{proposition}

At $p=1/5$ the standalone factor is $r=9$, so PPT observers see no loss beyond the standalone profile, while a global observer gains a constant. The witness uses a Bell input, a local channel on one qubit, and an entangled rank-one event.

\begin{proof}[Proof of \cref{prop:depol-separation}]
The PPT value is given by~\eqref{eq:local-depol-restricted} and~\eqref{eq:depol-single}, since $\Delta_{1/5}(9)=0$. For the global value, take $\rho=|\phi^+\rangle\langle\phi^+|$ with $|\phi^+\rangle=(|00\rangle+|11\rangle)/\sqrt2$, and let $\sigma=(\Phi\otimes\id)(\rho)$, where $\Phi$ acts on the first qubit with Kraus operators
\begin{equation}
 K_0=\begin{pmatrix}1&0\\0&-3/10\end{pmatrix},
 \qquad K_1=\frac{\sqrt{91}}{10}|0\rangle\langle1|.
 \label{eq:depol-kraus}
\end{equation}
They satisfy $K_0^\dagger K_0+K_1^\dagger K_1=I_2$, so $\sigma$ is a local-operation neighbor of $\rho$, namely
\begin{equation}
 \begin{aligned}
 \sigma={}&\frac12|00\rangle\langle00|+
 \frac{91}{200}|01\rangle\langle01|+
 \frac9{200}|11\rangle\langle11|\\
 &-\frac3{20}\bigl(|00\rangle\langle11|+|11\rangle\langle00|\bigr).
 \end{aligned}
 \label{eq:depol-sigma}
\end{equation}
Consider the joint binary event $M=|m\rangle\langle m|$, where
\begin{equation*}
 |m\rangle=\frac{|00\rangle+3|11\rangle}{\sqrt{10}}.
\end{equation*}
A direct application of $\Dep_{1/5}^{\otimes2}$ gives
\begin{equation}
 \Tr[M\Dep_{1/5}^{\otimes2}(\rho)]=\frac{301}{500},
 \qquad
 \Tr[M\Dep_{1/5}^{\otimes2}(\sigma)]=\frac{153}{2500}.
 \label{eq:depol-probs}
\end{equation}

Thus the deficit at $\gamma=9$ is $301/500-9(153/2500)=32/625$.
For $n>2$, append identical product states to both inputs and use $M\otimes I$.
The event is not PPT, since $M^{T_1}$ has eigenvalue $-3/10$.
\end{proof}

The witness detects the coherence between $|00\rangle$ and $|11\rangle$: the local channel damps this coherence and flips its sign without changing the marginal of the second qubit, and the event is tuned to read exactly that change. The rest of this section bounds how large such a gain can be.

\subsection{A Measure-and-Prepare Sandwich}
\label{subsec:measure-prepare-approach}

An unrestricted event need not become separable after compression, so the argument of \cref{sec:restricted} breaks down. Instead, we replace the adjoints of the \emph{unchanged} channels by measure-and-prepare maps. This turns any pullback into a separable operator of the form $\sum_x\mathcal A_i^\dagger(N_x)\otimes F_x$, to which the standalone guarantee applies term by term. To control an event and its complement simultaneously on entangled inputs, we compare maps in the completely positive order: $\mathcal S\preceq_{\mathrm{CP}}\mathcal T$ if $\mathcal T-\mathcal S$ is completely positive. The cost of the replacement is
\[
g(r)\coloneqq\max\Bigl\{1,\frac{2r-1}{3}\Bigr\},\qquad r\geq1,
\]
and $g(r)=1$ exactly when $r\leq2$.

\begin{lemma}[Measure-and-prepare sandwich]
\label{lem:qubit-measure-prepare-sandwich}
Let $\Lambda:\mathcal M_2\to\mathcal M_2$ be completely positive and unital, and suppose $\lambda_{\max}(\Lambda(N))\leq r\lambda_{\min}(\Lambda(N))$ for all $N\succeq0$, where $1\leq r<\infty$. Then there is a measure-and-prepare map $\mathcal T(N)=\sum_x\Tr(\tau_xN)F_x$, with states $\tau_x$ and operators $F_x\succeq0$, such that
\[
\Lambda\preceq_{\mathrm{CP}}\mathcal T\preceq_{\mathrm{CP}}g(r)\Lambda.
\]
No smaller coefficient depending only on $r$ suffices.
\end{lemma}

By~\eqref{eq:standalone-factor}, the hypothesis holds for $\Lambda=\mathcal A_j^\dagger$ with $r=r_j$. In terms of Choi operators, the lemma asks for a separable $S$ with $J(\Lambda)\preceq S\preceq g(r)J(\Lambda)$. Local filtering brings a full-rank Choi operator to Bell-diagonal form~\cite{VerstraeteDehaeneDeMoor2003} without changing the optimal factor. The hypothesis bounds the Hilbert projective diameter of $\Lambda$, a filtering invariant~\cite{ReebKastoryanoWolf2011}, and hence the Bloch contraction of the Bell-diagonal map, which in turn bounds the optimal separable factor by $g(r)$. Depolarizing maps attain $g(r)$, and a limiting argument covers singular Choi operators.

The proof proceeds in five steps. Step~1 reduces the lemma to a separable sandwich for the Choi operator and records the invariances of the best sandwich factor. Step~2 turns the hypothesis into a bound on the projective diameter of $\Lambda$. Step~3 applies local filtering, which preserves both the sandwich factor and the diameter, to reach a Bell-diagonal map with bounded Bloch contraction. Step~4 computes the optimal sandwich for Bell-diagonal operators. Step~5 removes the full-rank assumption and assembles the map $\mathcal T$.

\begin{proof}[Proof of \cref{lem:qubit-measure-prepare-sandwich}]
Throughout, $\Lambda:\mathcal M_2\to \mathcal M_2$ is completely positive and unital,
and $1\le r<\infty$ is a bound satisfying
\[
 \lambda_{\max}(\Lambda(N))\le r\lambda_{\min}(\Lambda(N))
 \qquad\text{for every }N\succeq0.
\]
The bound $r$ need not be the smallest one with this property.
We use the following Choi convention.
Given an orthonormal basis $\{|0\rangle,|1\rangle\}$ of
$\mathbb C^2$, the \emph{Choi operator} of a linear map
$\mathcal S:\mathcal M_2\to\mathcal M_2$ is
\[
 J(\mathcal S)\coloneqq(\mathcal S\otimes\id_2)(|\Omega\rangle\langle\Omega|)
 =\sum_{a,b}\mathcal S(|a\rangle\langle b|)\otimes|a\rangle\langle b|,
 \qquad |\Omega\rangle=\sum_a|a\rangle\otimes|a\rangle.
\]
We use this unnormalized convention, with output factor first.
Complete positivity of $\mathcal S$ is equivalent to $J(\mathcal S)\succeq0$,
and trace preservation is equivalent to the partial trace of
$J(\mathcal S)$ over the output factor being $I_2$.

\emph{Step 1: the separable sandwich factor.}
For a nonzero two-qubit positive operator $J$, define
\[
 \Sigma(J)\coloneqq\inf\{t\ge1:J\preceq S\preceq tJ,\ S\text{ separable}\},
\]
with value infinity if the feasible set is empty.
Positive scalar rescaling of $J$ leaves $\Sigma(J)$ unchanged,
so normalized and unnormalized Choi operators give the same
sandwich coefficient.
Invertible local congruences preserve this value: they preserve both
operator order and separability, and the inverse congruence gives
the reverse inequality. If $J_k\preceq S_k\preceq tJ_k$ with each $S_k$
separable, summing gives the same factor for $\sum_kJ_k$.

\emph{Step 2: projective diameter.}
Let $|\Omega\rangle=|00\rangle+|11\rangle$ and
$J=(\Lambda\otimes\id)(|\Omega\rangle\langle\Omega|)$.
First suppose $J\succ0$. Local filtering need not preserve unitality,
so we compare maps through a quantity invariant under those filters.
For positive definite operators, define the order factor and the
Hilbert projective metric by
\[
 M(X/Y)=\inf\{t>0:X\preceq tY\},\qquad
 h(X,Y)=\log\big(M(X/Y)M(Y/X)\big).
\]
The metric is invariant under
invertible congruence and scalar rescaling
\cite{ReebKastoryanoWolf2011}.
For $X\succ0$, unitality implies
$\Lambda(X)\succeq\lambda_{\min}(X)I\succ0$. The spectral assumption gives
\[
 h(\Lambda(X),I)
 =\log\frac{\lambda_{\max}(\Lambda(X))}{\lambda_{\min}(\Lambda(X))}
 \le\log r.
\]
The triangle inequality gives the projective diameter
\[
 \mathop{\rm diam}(\Lambda)\coloneqq\sup_{X,Y\succ0}h(\Lambda(X),\Lambda(Y))
 \le2\log r.
\]
\emph{Step 3: local filtering.}
The full-rank two-qubit local-filtering normal-form theorem
\cite{VerstraeteDehaeneDeMoor2003} gives invertible $A,B$ such
that $J'=(A\otimes B)J(A^\dagger\otimes B^\dagger)$ is
Bell diagonal. The associated map has the form
$\Lambda'(X)=A\Lambda(B^{\mathsf T}X\overline B)A^\dagger$.
Input congruence is a bijection on the positive cone and output
congruence is an isometry of $h$, so
$\mathop{\rm diam}(\Lambda')=\mathop{\rm diam}(\Lambda)$.
Every Bell projector has both reduced operators equal to $I/2$.
Thus, writing $P=\Tr J'$, the map associated with $(2/P)J'$ is
both unital and trace preserving. Denote this normalized map by
$\widehat\Lambda$. Scalar normalization changes neither the projective diameter
nor $\Sigma$. Writing a qubit state as
$(I+x_1\sigma_x+x_2\sigma_y+x_3\sigma_z)/2$, with Pauli
matrices $\sigma_x,\sigma_y,\sigma_z$, its Bloch action is
$x\mapsto(t_1x_1,t_2x_2,t_3x_3)$.
Put $a=\max_j|t_j|$. Since $J'\succ0$, every pure input has a
positive definite output under $\widehat\Lambda$, so $a<1$.
The two opposite outputs on the longest axis give a lower bound
$2\log((1+a)/(1-a))$ on the diameter; full-rank inputs approach
these endpoints. Every output has Bloch radius at most $a$, so its
projective distance to the center is at most
$\log((1+a)/(1-a))$. The triangle inequality bounds any pairwise distance by twice this
center-to-output value, matching the lower bound. Hence
\[
 \mathop{\rm diam}(\widehat\Lambda)=2\log\frac{1+a}{1-a}
 \le2\log r.
\]
Consequently,
\[
 a\le s\coloneqq\frac{r-1}{r+1}.
\]

\emph{Step 4: the Bell-diagonal sandwich.}
Write $J'=\sum_{k=1}^4p_k|\phi_k\rangle\langle\phi_k|$ in the
Bell basis, with $p_1$ largest and $P=\sum_kp_k$. A Bell-diagonal
two-qubit positive operator is separable exactly when its largest
weight is at most half the total weight
\cite{Horodecki1996}. Twirling a candidate sandwich by correlated
local Pauli unitaries preserves $J'$, separability, and order. Thus
we can restrict $S$ to Bell-diagonal weights $u_k$ with
$p_k\le u_k\le tp_k$. If $p_1>P-p_1$, separability implies
\[
 p_1\le u_1\le\sum_{k>1}u_k\le t(P-p_1).
\]
This is achieved by $u_1=p_1$ and
$u_k=tp_k$ for $k>1$, at $t=p_1/(P-p_1)$; the sum of the last
three weights then equals $u_1$, and no individual weight exceeds
it. If $p_1\le P/2$, $J'$ itself is separable. Hence
\begin{equation}
 \Sigma(J')=\max\{1,p_1/(P-p_1)\}.
 \label{eq:bell-sandwich-factor}
\end{equation}
The Bell weights of the normalized Bloch-diagonal map satisfy
\[
 \frac{p_1}{P}\le\frac{1+|t_1|+|t_2|+|t_3|}{4}
 \le\frac{1+3a}{4}.
\]
For $a\le1/3$ this proves separability. Otherwise
\[
 \Sigma(J)=\Sigma(J')\le\frac{1+3a}{3-3a}
 \le\frac{1+3s}{3-3s}=\frac{2r-1}{3}.
\]
Together these cases give $\Sigma(J)\le g(r)$.
For the depolarizing map with Bloch contraction $s=(r-1)/(r+1)$,
\eqref{eq:bell-sandwich-factor} is exactly $g(r)$, proving the
single-map optimality asserted in \cref{lem:qubit-measure-prepare-sandwich}
(see \cref{rem:single-map-optimality}).

\emph{Step 5: singular Choi operators and the map $\mathcal T$.}
For $0<\nu<1$, set
$\Lambda_\nu=(1-\nu)\Lambda+\nu\Dep_1$, where
$\Dep_1(X)=\Tr(X)I/2$. This map is completely positive and
unital, and its Choi operator is
$J_\nu=(1-\nu)J+\nu I_4/2\succ0$.
For any $X\succeq0$, put $c=\nu\Tr(X)/2\ge0$. Since $r\ge1$,
\[
 \begin{aligned}
 \lambda_{\max}(\Lambda_\nu(X))
 &=(1-\nu)\lambda_{\max}(\Lambda(X))+c\\
 &\le r(1-\nu)\lambda_{\min}(\Lambda(X))+rc\\
 &=r\lambda_{\min}(\Lambda_\nu(X)).
 \end{aligned}
\]
This also covers zero outputs: if $\Lambda(X)=0$ and $X\ne0$, then
$\Lambda_\nu(X)=cI$ with $c>0$; for $X=0$, all terms vanish.
Thus $\Lambda_\nu$ satisfies the same spectral bound $r$, and the
full-rank case supplies $J_\nu\preceq S_\nu\preceq g(r)J_\nu$.
Since $0\preceq S_\nu\preceq g(r)J_\nu$, these operators are uniformly
bounded. Along a sequence $\nu\downarrow0$, choose a convergent
subsequence with limit $S$. Closedness of operator order and of the
finite-dimensional separable cone gives $J\preceq S\preceq g(r)J$, with
$S$ separable.

Let $S$ be the separable operator just constructed, so
$J(\Lambda)\preceq S\preceq g(r)J(\Lambda)$, and define the linear map
$\mathcal T$ by $J(\mathcal T)=S$. Positivity of $S$,
$S-J(\Lambda)$, and $g(r)J(\Lambda)-S$ shows that
$\mathcal T$, $\mathcal T-\Lambda$, and
$g(r)\Lambda-\mathcal T$ are completely positive. Thus
\[
 \Lambda\preceq_{\mathrm{CP}}\mathcal T\preceq_{\mathrm{CP}}g(r)\Lambda.
\]
A separable decomposition, with scalar weights absorbed into its first
factors, has the form
\[
 S=\sum_xF_x\otimes\tau_x^{\mathsf T},\qquad
 F_x\succeq0,\quad\tau_x\in\mathcal D(\mathbb C^2).
\]
The Choi convention then gives
$\mathcal T(N)=\sum_x\Tr(\tau_xN)F_x$.
Evaluating the CP-order bounds on the identity yields
$I\preceq\mathcal T(I)=\sum_xF_x\preceq g(r)I$.

For any reference $R$ and positive joint operator $M$, complete
positivity of the two difference maps gives
\[
 (\Lambda\otimes\id_R)(M)
 \preceq(\mathcal T\otimes\id_R)(M)
 \preceq g(r)(\Lambda\otimes\id_R)(M).
\]
The middle operator is separable by the measure-and-prepare form.
Neither $R$ nor $M$ enters the choice of $\mathcal T$, so these bounds
hold simultaneously for every event and its complement.
\end{proof}

\begin{remark}[Optimality of the sandwich coefficient]
\label{rem:single-map-optimality}
The coefficient $g(r)$ in \cref{lem:qubit-measure-prepare-sandwich} cannot be improved uniformly over qubit channels. To see this, consider the depolarizing map
\[
 \Lambda_s(N)\coloneqq sN+(1-s)\Tr(N)I/2,
 \qquad 0\leq s<1,
\]
whose pure-privacy factor is $r=(1+s)/(1-s)$. Its normalized Choi operator is Bell diagonal, with one eigenvalue $(1+3s)/4$ and three eigenvalues $(1-s)/4$. By \eqref{eq:bell-sandwich-factor}, the smallest $t$ for which a separable operator $S$ satisfies
\[
 J(\Lambda_s)\preceq S\preceq tJ(\Lambda_s)
\]
is
\[
 t_{\min}=\max\left\{1,\frac{1+3s}{3(1-s)}\right\}=g(r).
\]
Thus the universal coefficient in \cref{lem:qubit-measure-prepare-sandwich} is optimal. This does not imply that the composition bound in \cref{thm:unrestricted-approx-composition} is tight.
\end{remark}

\subsection{Composition Bounds}
\label{subsec:global-composition-bounds}

At a changed register $i$, tensoring the comparison maps of the unchanged channels costs
\[
G_i\coloneqq\prod_{j\neq i}g(r_j).
\]

\begin{theorem}[Unrestricted approximate composition]
\label{thm:unrestricted-approx-composition}
Fix $i\in[n]$. Suppose $\mathcal A_i$ is $(\log\gamma,\delta)$-QDP and $r_j<\infty$ for all $j\neq i$. Then $\mathcal A$ is $(\log\gamma',\delta')$-QDP at register $i$ against unrestricted measurements, where
\[
\gamma'=\frac{\gamma G_i}{1+(G_i-1)\delta},\qquad\delta'=\frac{G_i\delta}{1+(G_i-1)\delta}.
\]
The bound holds for every ordered pair with $\Tr_i\rho=\Tr_i\sigma$.
\end{theorem}

Only the unchanged channels need finite pure-privacy factors; the changed channel may be only approximately private.

\begin{proof}[Proof of \cref{thm:unrestricted-approx-composition}]
For each $j\ne i$, choose a map $\mathcal T_j$ from \cref{lem:qubit-measure-prepare-sandwich} for $\mathcal A_j^\dagger$. Set
\[
 \mathcal A_{\bar i}\coloneqq\bigotimes_{j\ne i}\mathcal A_j,
 \qquad \mathcal T_{\bar i}\coloneqq\bigotimes_{j\ne i}\mathcal T_j.
\]
The tensor product $\mathcal T_{\bar i}$ is again measure-and-prepare, and the CP-order bounds give
\[
 \mathcal A_{\bar i}^\dagger\preceq_{\mathrm{CP}}
 \mathcal T_{\bar i}\preceq_{\mathrm{CP}}
 G_i\mathcal A_{\bar i}^\dagger.
\]
Since $\mathcal A_{\bar i}^\dagger$ is unital, the operator $W\coloneqq\mathcal T_{\bar i}(I)$ satisfies $I\preceq W\preceq G_iI$.

Take an arbitrary joint event $0\preceq M\preceq I$. Define its actual pullback and the comparison operator by
\[
 B\coloneqq\mathcal A^\dagger(M),\qquad
 \widetilde B\coloneqq
 (\mathcal A_i^\dagger\otimes\mathcal T_{\bar i})(M).
\]
Applying the CP-order comparison to $M$ and $I-M$ yields, respectively,
\[
 B\preceq\widetilde B\preceq G_iB,
 \qquad
 0\preceq I_i\otimes W-\widetilde B\preceq G_i(I-B).
\]
The same $W$ occurs in both inequalities because both use the same map $\mathcal T_{\bar i}$.

To apply the local privacy guarantee, take a measure-and-prepare representation of $\mathcal T_{\bar i}$,
\[
 \mathcal T_{\bar i}(Y)
 =\sum_x\Tr(\tau_xY)F_x,
 \qquad\sum_xF_x=W,
\]
where $\tau_x$ are states on the unchanged output system and $F_x\succeq0$ act on its input. Contracting $M$ against $\tau_x$ gives a local effect
\[
 N_x\coloneqq\Tr_{\mathcal K_{\bar i}}
 [(I_{\mathcal K_i}\otimes\tau_x)M],
 \qquad 0\preceq N_x\preceq I_{\mathcal K_i}.
\]
Consequently,
\[
 \widetilde B
 =\sum_x\mathcal A_i^\dagger(N_x)\otimes F_x.
\]

Now let $\rho,\sigma$ have the same unchanged marginal $\beta\coloneqq\Tr_i\rho=\Tr_i\sigma$. For each $x$, condition the two input states on $F_x$ by setting
\[
 \rho_x\coloneqq\Tr_{\bar i}
 [(I_i\otimes F_x^{1/2})\rho(I_i\otimes F_x^{1/2})],
\]
with $\sigma_x$ defined in the same way. These operators are positive and have the common trace $t_x\coloneqq\Tr(F_x\beta)$. If $t_x>0$, their normalized versions are input states to $\mathcal A_i$; if $t_x=0$, both vanish. Applying standalone $(\log\gamma,\delta)$-QDP to $N_x$ and summing over $x$ gives
\[
 \Tr(\widetilde B\rho)
 \leq\gamma\Tr(\widetilde B\sigma)
 +\delta\Tr(W\beta).
\]

For $\tau=\rho,\sigma$, write $p_\tau\coloneqq\Tr(B\tau)$ and $\widetilde p_\tau\coloneqq\Tr(\widetilde B\tau)$, and put $w\coloneqq\Tr(W\beta)$. Thus
\[
 \widetilde p_\rho\leq\gamma\widetilde p_\sigma+\delta w.
\]
The $p_\tau$ are the actual event probabilities. The $\widetilde p_\tau$ are comparison weights and need not be probabilities, since $\mathcal T_{\bar i}$ need not be unital. The operator bounds imply
\[
 p_\rho\leq\widetilde p_\rho,
 \qquad \widetilde p_\sigma\leq G_ip_\sigma,
 \qquad w-\widetilde p_\rho\leq G_i(1-p_\rho).
\]
The last inequality uses $I-M$. Combining all three estimates and using $0\leq\delta\leq1$, we obtain
\[
 \begin{aligned}
 (1-\delta)p_\rho
 &\leq(1-\delta)\widetilde p_\rho\\
 &\leq\gamma\widetilde p_\sigma
       +\delta(w-\widetilde p_\rho)\\
 &\leq\gamma G_ip_\sigma+\delta G_i(1-p_\rho).
 \end{aligned}
\]
Rearranging yields
\[
 [1+(G_i-1)\delta]p_\rho
 \leq\gamma G_ip_\sigma+G_i\delta,
\]
which is exactly $p_\rho\leq\gamma'p_\sigma+\delta'$. Since the argument applies to all equal-marginal ordered pairs and arbitrary events, it proves the theorem.
\end{proof}

The proof replaces the unrestricted event by a separable comparison rather than asserting that the event itself is separable. It is the bound on the complementary event that improves the parameters beyond $(\gamma G_i,G_i\delta)$.

\subsection{Consequences}
\label{subsec:global-consequences}

Since $g(r)=1$ for $r\leq2$, the theorem recovers the maximum rule in a high-privacy regime.

\begin{corollary}[Unrestricted maximum rule]
\label{cor:unrestricted-maximum-profile}
If $r_j\leq2$ for all $j\neq i$, then $\Delta_{\mathcal A,i}^{\mathrm{ALL}}(\gamma)=\Delta_i(\gamma)$ for all $\gamma\geq1$. In particular, if $r_j\leq2$ for all $j\in[n]$, then $\mathcal A$ obeys the maximum rule against all measurements.
\end{corollary}

\begin{proof}[Proof of \cref{cor:unrestricted-maximum-profile}]
Under the hypothesis, $G_i=1$. Applying \cref{thm:unrestricted-approx-composition} with $\delta=\Delta_i(\gamma)$ gives the upper bound with unchanged parameters. For the reverse inequality, choose a product input with only its $i$th factor changed and measure only the corresponding output. Taking the maximum over $i$ proves the overall equality.
\end{proof}

There is also a structural interpretation. When $r_j\leq2$, the two CP-order inequalities in \cref{lem:qubit-measure-prepare-sandwich} force $\mathcal T_j=\mathcal A_j^\dagger$. Thus the unchanged channels themselves admit measure-and-prepare representations and are entanglement breaking. This explains why collective readout cannot increase the worst-case privacy profile under the stated condition. The condition is sufficient; it is not asserted to characterize all channels for which the maximum rule holds.

More generally, the theorem controls the entire approximate profile. Substituting $\delta=\Delta_i(\gamma)$ gives
\[
 \Delta_{\mathcal A,i}^{\mathrm{ALL}}
 \!\left(\frac{\gamma G_i}{1+(G_i-1)\Delta_i(\gamma)}\right)
 \leq\frac{G_i\Delta_i(\gamma)}{1+(G_i-1)\Delta_i(\gamma)}.
\]
This compares the joint and standalone profiles at different multiplicative factors; it should not be read as a pointwise estimate at the original $\gamma$.

\begin{remark}[Dimension of the changed channel]
\label{rem:changed-channel-dimension}
\cref{thm:unrestricted-approx-composition} and the equality at register $i$ in \cref{cor:unrestricted-maximum-profile} remain valid when $\mathcal A_i$ has arbitrary finite input and output dimensions, provided the unchanged channels are qubit-to-qubit and satisfy the respective hypotheses. Only those unchanged channels are approximated in \cref{lem:qubit-measure-prepare-sandwich}; the conditional-state argument at the changed register uses no qubit-specific property.
\end{remark}

\begin{remark}[Entanglement-breaking unchanged channels]
\label{rem:eb-unchanged}
The proof of \cref{thm:unrestricted-approx-composition} uses the sandwich only through the measure-and-prepare map $\mathcal T_{\bar i}$ and the factor $G_i$. Suppose that every unchanged channel is entanglement breaking, that is, $\mathcal A_j(\omega)=\sum_x\Tr(E_x\omega)\,\sigma_x$ for a POVM $\{E_x\}$ and states $\sigma_x$~\cite{HorodeckiShorRuskai2003}. Then $\mathcal A_j^\dagger(N)=\sum_x\Tr(\sigma_xN)\,E_x$ is itself measure-and-prepare, and the proof applies with $\mathcal T_j=\mathcal A_j^\dagger$, $W=I$, and $G_i=1$. Hence $\Delta^{\mathrm{ALL}}_{\mathcal A,i}=\Delta_i$ whenever the unchanged channels are entanglement breaking, with no condition on their pure-privacy factors and in any finite dimensions. As noted after \cref{cor:unrestricted-maximum-profile}, qubit channels with $r_j\leq2$ are entanglement breaking, so the corollary is a special case. The converse fails: the completely dephasing qubit channel is entanglement breaking but has $r_j=\infty$.
\end{remark}

Although $g(r)$ is optimal for a single map (\cref{rem:single-map-optimality}), the tensored bound need not be tight; \cref{subsec:depolarizing-benchmark} quantifies the remaining gap for the depolarizing family.

\subsection{The Depolarizing Benchmark}
\label{subsec:depolarizing-benchmark}

We return to the depolarizing family and compare the bounds of this section. Every restricted class has exactly the standalone profile by~\eqref{eq:local-depol-restricted}. For unrestricted measurements, \cref{cor:unrestricted-maximum-profile} gives the same profile whenever $r\leq2$, or equivalently $p\geq2/3$:
\begin{equation}
 \Delta_{\Dep_p^{\otimes n}}^{\mathrm{ALL}}(\gamma)=\Delta_p(\gamma)
 \qquad(p\geq2/3,\ \gamma\geq1).
 \label{eq:depol-highnoise}
\end{equation}

For smaller $p$ we have upper and lower bounds. The witness of \cref{prop:depol-separation} extends to arbitrary $0<p\leq1$. With $q=1-p$, use the same Bell source and take
\begin{equation*}
 K_0=\operatorname{diag}(1,-u),\quad
 K_1=\sqrt{1-u^2}|0\rangle\langle1|,\quad
 u=\frac{\sqrt{1-q^2}}{2},
\end{equation*}
with the event $M_q=|m_q\rangle\langle m_q|$ defined by
\begin{equation*}
 |m_q\rangle=\sqrt{\frac{1-q}{2}}|00\rangle+
 \sqrt{\frac{1+q}{2}}|11\rangle.
\end{equation*}
The two inputs have the same marginal $I_2/2$ on the second qubit, and for $p=1/5$ the construction reduces to that of \cref{prop:depol-separation}. The corresponding event probabilities, computed in \cref{app:witness-general}, are
\begin{equation}
 \begin{aligned}
 a(q)&\coloneqq\frac{1+q^2+2q^2\sqrt{1-q^2}}{4},\\
 b(q)&\coloneqq\frac{(1-q^2)(2-q^2)}8.
 \end{aligned}
 \label{eq:depol-general-probs}
\end{equation}
Consequently, for any $n\geq2$ and $\gamma\geq1$, the joint unrestricted profile obeys
\begin{equation}
 \Delta_{\Dep_p^{\otimes n}}^{\mathrm{ALL}}(\gamma)
 \geq\max\bigl\{\Delta_p(\gamma),\ [a(q)-\gamma b(q)]_+\bigr\}.
 \label{eq:depol-lower-profile}
\end{equation}
\begin{figure}[ht]
\centering
\includegraphics[width=.8\linewidth]{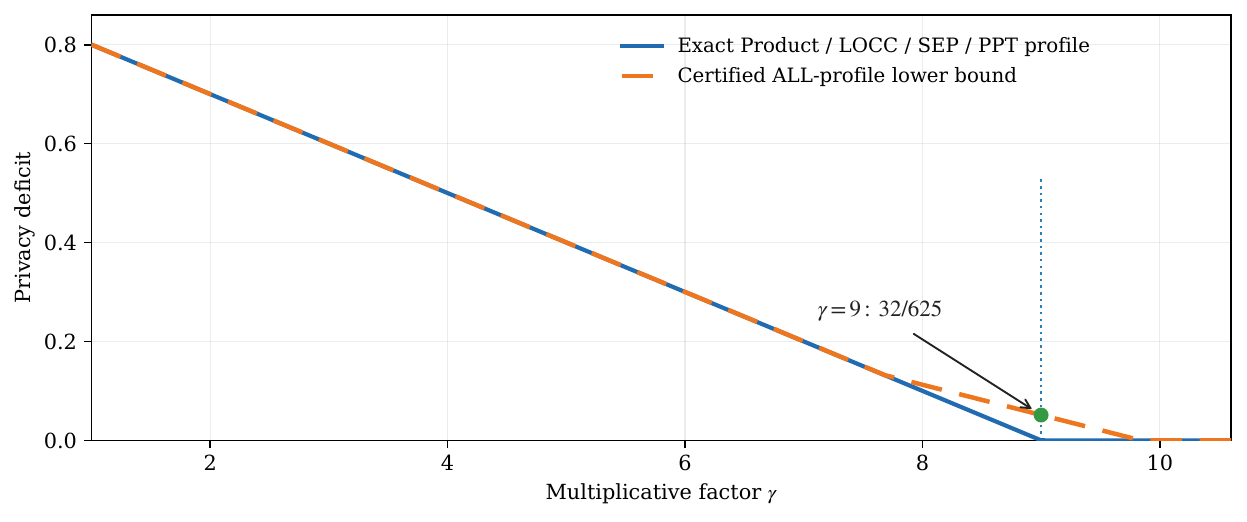}
\caption{Two copies of $\Dep_{1/5}$. The exact restricted profile, equal to the standalone profile $\Delta_{1/5}(\gamma)$ by \cref{thm:restricted-maximum}, and the certified lower bound~\eqref{eq:depol-lower-profile} on the unrestricted profile. The second curve is not asserted to be the exact unrestricted profile. At $\gamma=9$, the PPT profile is zero whereas the global witness gives $32/625$.}
\label{fig:depol-profile}
\end{figure}

In particular, the ratio \rev{$a(q)/b(q)$} provides a lower bound on the optimal pure-privacy factor. Applying \cref{thm:unrestricted-approx-composition} with $\gamma=r$ and $\delta=0$, and combining the result with the standalone and witness lower bounds, gives
\begin{equation}
 \max\left\{r,\frac{2(1+q^2+2q^2\sqrt{1-q^2})}{(1-q^2)(2-q^2)}\right\}
 \leq e^{\varepsilon^*(\Dep_p^{\otimes n})}
 \leq r\,g(r)^{n-1}.
 \label{eq:depol-purebounds}
\end{equation}
For $p=1/5$, the lower bound becomes $1505/153$, which is strictly larger than the standalone factor $r=9$, and for two components the upper bound is $9\,g(9)=51$; \cref{fig:depol-profile} plots the two-qubit profiles behind these bounds. These are certified lower and upper bounds, not an exact determination of the unrestricted factor. Numerically, the lower bound exceeds $r$ exactly when $0<p<p_\star$ with $p_\star\approx0.3042$, so our bounds leave the range $p_\star\leq p<2/3$ undetermined. \Cref{tab:depolarizing-panorama} in the introduction summarizes the three regimes.

\subsection{An Exact Variational Form for Two Qubits}
\label{subsec:depol-variational}

\Cref{prop:depol-separation} gives a feasible privacy deficit, but need not attain the unrestricted optimum. For two qubits, \cref{thm:exact-compressed-profile} supplies a precise description of the remaining optimization. The unchanged input system already has dimension two, so every smaller complementary subspace embeds into the full second-qubit space. The full equal-marginal SDP therefore captures every compressed branch. By exchange symmetry, it suffices to consider a change at the first site.

Depolarizing channels are self-adjoint and covariant under local unitaries. Accordingly, rank-one output projections can be parametrized, up to local unitaries, by Schmidt vectors
\begin{equation}
 |m_d\rangle=\sqrt{\frac{1-d}{2}}|00\rangle+
 \sqrt{\frac{1+d}{2}}|11\rangle,\qquad 0\leq d\leq1,
 \label{eq:depol-schmidt}
\end{equation}
with pulled-back tests
\begin{equation}
 H_{p,d}\coloneqq\Dep_p^{\otimes2}(|m_d\rangle\langle m_d|).
 \label{eq:depol-test}
\end{equation}
Rank-one tests alone do not determine an approximate-privacy profile, since an optimal event may have higher rank (\cref{rem:depol-high-rank}). For the present channel, the contribution of higher-rank events is controlled by the standalone profile.

\begin{corollary}[Exact variational form of the two-qubit profile]
\label{cor:depol-sdp}
For $0<p\leq1$ and $\gamma\geq1$,
\begin{equation}
 \Delta_{\Dep_p^{\otimes2}}^{\mathrm{ALL}}(\gamma)
 =\max\left\{\Delta_p(\gamma),\ \max_{0\leq d\leq1}L_{\gamma,1}(H_{p,d})\right\}.
 \label{eq:depol-sdp}
\end{equation}
Here $L_{\gamma,1}$ is the equal-marginal SDP of \cref{subsec:equal-marginal-relaxation}, and the outer maximum is attained.
\end{corollary}

\begin{proof}
For each ordered input pair, the event-probability deficit is linear in the effect, so its maximum over unrestricted effects is attained by a projection. \Cref{thm:exact-compressed-profile} applies without further compression: the unchanged input is already a qubit, and every smaller complement subspace embeds into it. For rank-one projections, local-unitary covariance reduces the pulled-back test to $H_{p,d}$ and yields $\max_{0\le d\le1}L_{\gamma,1}(H_{p,d})$. We bound the remaining projection ranks.

A direct evaluation of $H_{p,d}=\rev{\Dep_p^{\otimes2}}(|m_d\rangle\langle m_d|)$ gives the spectrum
\begin{equation}
\begin{aligned}
h_{\pm}(d)&=\frac{1+q^2\pm2q\sqrt{q^2+(1-q^2)d^2}}{4},\\
h_0&=\frac{1-q^2}{4}\qquad\text{(multiplicity two)},
\end{aligned}
\label{eq:depol-hpd-spectrum}
\end{equation}
where $h_+(d)\ge h_0\ge h_-(d)$.
For a rank-two projection $P$, self-adjointness of $\rev{\Dep_p^{\otimes2}}$ and the Ky Fan principle imply
\begin{align}
\lambda_{\max}(\rev{\Dep_p^{\otimes2}}(P))
&=\max_{\|v\|=1}\Tr\bigl[P\,\rev{\Dep_p^{\otimes2}}(|v\rangle\langle v|)\bigr]\notag\\
&\le\max_{0\le d\le1}\bigl(h_+(d)+h_0\bigr)
\le\frac{1+q}{2}.
\label{eq:depol-ranktwo-upper}
\end{align}
Applying the same estimate to $I-P$, and using $\rev{\Dep_p^{\otimes2}}(I)=I$, yields
$\lambda_{\min}(\rev{\Dep_p^{\otimes2}}(P))\ge(1-q)/2$.
Consequently, for any input states $\rho,\sigma$,
\begin{equation}
\Tr\bigl[P\rev{\Dep_p^{\otimes2}}(\rho-\gamma\sigma)\bigr]
\le\frac{1+q}{2}-\gamma\frac{1-q}{2}.
\label{eq:depol-standalone-signed}
\end{equation}
Equality holds for the local event $P=|0\rangle\langle0|\otimes I_2$ and the product neighbors $\rho=|00\rangle\langle00|$, $\sigma=|10\rangle\langle10|$. Together with the empty event, this yields the standalone branch $\Delta_p(\gamma)=[(1+q)/2-\gamma(1-q)/2]_+$.

For a rank-three projection, write $P=I-|v\rangle\langle v|$. \Cref{eq:depol-hpd-spectrum} implies
\begin{equation}
\frac{(1-q)^2}{4}I\preceq
\rev{\Dep_p^{\otimes2}}(|v\rangle\langle v|)
\preceq\frac{(1+q)^2}{4}I.
\end{equation}
Using $\rev{\Dep_p^{\otimes2}}(P)=I-\rev{\Dep_p^{\otimes2}}(|v\rangle\langle v|)$, its deficit is bounded above by
\begin{equation}
\frac{1+q}{2}-\gamma\frac{1-q}{2}
-\frac{(\gamma-1)(1-q^2)}4
\le\frac{1+q}{2}-\gamma\frac{1-q}{2}.
\label{eq:depol-rankthree}
\end{equation}
The zero and identity projections contribute $0$ and $1-\gamma\le0$, respectively. Thus all projection ranks are covered by the rank-one SDP branch and $\Delta_p(\gamma)$, proving the formula.

Finally, $H_{p,d}$ depends continuously on $d$, and $L_{\gamma,1}(B)$ is continuous in $B$, being the maximum of a linear functional over a fixed compact set of equal-marginal state pairs. The maximum over $d\in[0,1]$ is therefore attained.
\end{proof}

\Cref{cor:depol-sdp} reduces the unrestricted profile to a one-parameter family of fixed-event SDPs, and \cref{lem:equal-marginal-duality} supplies their dual certificates. The test operator $H_{p,d}$ is invariant under the local unitaries $U_\theta\otimes\overline{U_\theta}$ with $U_\theta=\operatorname{diag}(1,e^{i\theta})$, so the dual operator can be taken diagonal, and each program reduces to four explicit inequalities in two real variables and the objective (\cref{cor:depol-scalar}, \cref{app:depol-scalar}).

The $\Delta_p(\gamma)$ term accounts for higher-rank measurement events. For the rank-one branch, the witness of \cref{prop:depol-separation} and its extension in \cref{subsec:depolarizing-benchmark} correspond to $d=q$ and a particular neighboring pair with unchanged marginal $I_2/2$. \Cref{cor:depol-sdp} instead maximizes over $d$ and all equal-marginal input pairs, optimizing their common marginal rather than fixing it to $I_2/2$. Thus the witness need not attain the unrestricted profile.

The following example shows that rank-one events can indeed fail to attain an approximate-privacy profile.

\begin{remark}[Higher-rank events in approximate privacy]
\label{rem:depol-high-rank}
Individual rank-one events need not attain the profile for approximate privacy. Consider $\mathcal E=\Dep_{1/2}\otimes\Dep_1$, where $\Dep_1(X)=\Tr(X)I_2/2$. For arbitrary inputs $\rho,\sigma$, let $\rho_1=\Tr_2\rho$ and $\sigma_1=\Tr_2\sigma$. Then
\begin{equation}
\mathcal E(\rho)-2\mathcal E(\sigma)=G\otimes I_2/2,
\qquad G=\tfrac12\rho_1-\sigma_1-\tfrac14I_2.
\end{equation}
Since $G\preceq I_2/4$ and $\Tr G=-1$, it has at most one positive eigenvalue. Every rank-one event therefore has deficit at most $1/8$, while the unrestricted hockey-stick divergence is $\Tr(G_+)\le1/4$. For the locally neighboring states $\rho=|00\rangle\langle00|$ and $\sigma=|10\rangle\langle10|$, however,
\begin{equation}
\mathcal E(\rho)-2\mathcal E(\sigma)
=\tfrac18\operatorname{diag}(1,1,-5,-5).
\end{equation}
The rank-two event $|0\rangle\langle0|\otimes I_2$ attains deficit $1/4$. Hence $\Delta_{\mathcal E}^{\mathrm{ALL}}(2)=1/4$, even though no individual rank-one event gives a deficit greater than $1/8$. A coarse-grained event of a rank-one POVM may, of course, have higher rank.
\end{remark}

\section{Privacy at \texorpdfstring{$\gamma=1$}{gamma = 1} and Quantum Optimal Transport}
\label{sec:transport}

For $\gamma>1$, privacy is an asymmetric comparison: an event may be up to $\gamma$ times likelier under one member of a neighboring pair than under the other. At $\gamma=1$ the asymmetry disappears, and the profile asks a simpler question: how far apart can a local change at one register push the outputs? This is a question about distances between states, studied independently of privacy. De Palma, Marvian, Trevisan, and Lloyd~\cite{DePalmaMarvianTrevisanLloyd2021} introduced a quantum Wasserstein distance of order one that charges one unit for every change confined to one register, and a variant in which the change must be produced by a channel on that register. The variant is generated exactly by our neighboring pairs, so at $\gamma=1$ the profile is dual to it. Our tools give new information about both norms: their exact contraction under tensor products of qubit channels (\cref{thm:transport-contraction}), with a consequence for noisy circuits (\cref{cor:transport-memory}) and for privacy (\cref{cor:transport-endpoint}); a finite-dimensional formula for the dual; and their separation beyond two qubits (\cref{prop:transport-separation}).

\subsection{Two Transport Norms and the Bridge}
\label{subsec:transport-bridge}

Consider $n$ registers with $\mathcal H=\bigotimes_{i=1}^n\mathcal H_i$, as in \cref{sec:preliminaries}. A transport norm on states is built from elementary moves, each assigned cost one, and measures a difference of states by the cheapest way to write it as a combination of such moves. Here the two candidate moves are the two conditions of \cref{sec:characterization}: equal marginals on the complement of one register, and local reachability at one register,
\[
\mathcal C_{\mathrm{EM}}=\bigcup_{i=1}^n\bigl\{\rho-\sigma:\Tr_i\rho=\Tr_i\sigma\bigr\},
\qquad
\mathcal C_{\mathrm{LO}}=\bigcup_{i=1}^n\bigl\{\rho-\sigma:\rho\sim_i\sigma\bigr\}.
\]
Both sets are symmetric. For a traceless Hermitian $X$, let $\|X\|_{W_1}$ and $\|X\|_{\mathrm{LO}}$ be the smallest $c\geq0$ such that $X$ lies in $c$ times the convex hull of $\mathcal C_{\mathrm{EM}}$ and of $\mathcal C_{\mathrm{LO}}$, respectively. The first is the quantum Wasserstein distance of order one of~\cite{DePalmaMarvianTrevisanLloyd2021}; the second is the alternative norm defined in its Appendix~A from one-site channels. Neighbors have equal marginals, so $\|X\|_{W_1}\leq\|X\|_{\mathrm{LO}}$, and De Palma et al.\ prove $\|X\|_{\mathrm{LO}}\leq2(1-d^{-2})\|X\|_{W_1}$ when every register has dimension~$d$. The two norms thus differ exactly by the gap between equal marginals and local reachability, the gap that \cref{sec:characterization} closes after compression. Since every move has trace norm at most two, both norms are at least half the trace norm.

A norm of this kind is determined by its dual, which tests observables against single moves. For a Hermitian observable $H$, write
\[
\kappa_i(H)\coloneqq\sup_{\rho\sim_i\sigma}\Tr[H(\rho-\sigma)],
\qquad
\lambda_i(H)\coloneqq\sup_{\Tr_i\rho=\Tr_i\sigma}\Tr[H(\rho-\sigma)],
\]
the largest change of the expectation of $H$ under one move at register $i$. (The subscript names a register; $\lambda_i$ is unrelated to the eigenvalues $\lambda_{\max},\lambda_{\min}$ of \cref{subsec:standalone}.) Both are symmetric in $\rho$ and $\sigma$, so they bound $|\Tr[H(\rho-\sigma)]|$, and by duality of gauges
\begin{equation}
\|X\|_{\mathrm{LO}}=\sup\Bigl\{\Tr(HX):\ \max_i\kappa_i(H)\leq1\Bigr\},
\qquad
\|X\|_{W_1}=\sup\Bigl\{\Tr(HX):\ \max_i\lambda_i(H)\leq1\Bigr\}.
\label{eq:transport-duality}
\end{equation}
In words, an observable whose expectation moves by at most one under every single move certifies a lower bound on the norm, and the best such observable gives the norm exactly.

Comparing with \cref{def:privacy-profile} gives the bridge. At $\gamma=1$, the deficit of an event is a difference of two acceptance probabilities, so
\begin{equation}
\Delta^{\mathrm{ALL}}_{\mathcal A,i}(1)=\sup_{0\preceq M\preceq I}\kappa_i\bigl(\mathcal A^\dagger(M)\bigr)
=\sup_{\rho\sim_i\sigma}\tfrac12\|\mathcal A(\rho)-\mathcal A(\sigma)\|_1 .
\label{eq:transport-bridge}
\end{equation}
The privacy profile at $\gamma=1$ is therefore the dual seminorm $\kappa_i$ evaluated on pullbacks of events. The identity itself is a matter of definitions; its content is that results about the profile become results about the transport norm, and conversely.

\subsection{Exact Contraction under Local Noise}
\label{subsec:transport-contraction}

How much does local noise shrink transport distances? For a single qubit the answer is elementary. Write qubit states as $(I+x\cdot\sigma)/2$ with $x\in\mathbb R^3$, $|x|\leq1$, and $\sigma=(\sigma_x,\sigma_y,\sigma_z)$, as in \cref{sec:global}. A qubit channel $\mathcal E$ acts on Bloch vectors by an affine map $x\mapsto\Theta x+t$, with a real $3\times3$ \emph{Bloch matrix} $\Theta$ and a translation $t\in\mathbb R^3$; equivalently, $\mathcal E(\sigma_b)=\sum_a\Theta_{ab}\sigma_a$ and $\mathcal E(I)=I+t\cdot\sigma$. The trace distance between two outputs is the Euclidean distance between Bloch vectors, so $\mathcal E$ shrinks it by at most $\|\Theta\|$, the largest singular value of $\Theta$, and the translation $t$, which is nonzero exactly when $\mathcal E$ is not unital, plays no role. The question is whether this one-qubit factor survives in many-qubit transport norms, where inputs may be entangled across registers. The next lemma is the key to showing that it does.

\begin{lemma}[Signed unitary decomposition]
\label{lem:signed-unitary}
Let $\mathcal E$ be a qubit channel with $\|\Theta\|>0$. There are probabilities $p_k$, signs $\epsilon_k\in\{\pm1\}$, and qubit unitaries $U_k$, at most eight of each, such that for every Hermitian $X$ on $\mathbb C^2\otimes\mathcal R$ with $\Tr_1X=0$,
\[
(\mathcal E\otimes\id_{\mathcal R})(X)=\|\Theta\|\sum_kp_k\epsilon_k\,(U_k\otimes I)X(U_k\otimes I)^\dagger.
\]
If $\|\Theta\|=0$, then $(\mathcal E\otimes\id_{\mathcal R})(X)=0$ for every such $X$.
\end{lemma}

The lemma says that on differences of states with equal marginals on the complement, any qubit channel acts as $\|\Theta\|$ times a signed average of unitary conjugations. The normalized map $\Theta/\|\Theta\|$ need not come from a channel; the point is that in three dimensions every contraction is an average of signed rotations, obtained from its singular value decomposition, and rotations are exactly unitary conjugations (\cref{app:transport-gates}).

The contraction theorem combines this lemma with the mechanism behind the maximum rule: the channels on the other registers commute with any operation on register $i$, so applying them to a neighboring pair yields a neighboring pair at the same register.

\begin{theorem}[Exact contraction of the transport norms]
\label{thm:transport-contraction}
Let $\mathcal E=\bigotimes_{i=1}^n\mathcal E_i$ be a tensor product of qubit channels with Bloch matrices $\Theta_i$. For every Hermitian $H$ and every $i\in[n]$,
\begin{equation}
\kappa_i(\mathcal E^\dagger H)\leq\|\Theta_i\|\,\kappa_i(H),
\qquad
\lambda_i(\mathcal E^\dagger H)\leq\|\Theta_i\|\,\lambda_i(H).
\label{eq:transport-sitewise}
\end{equation}
Consequently,
\[
\sup_{X\neq0}\frac{\|\mathcal E(X)\|_{\mathrm{LO}}}{\|X\|_{\mathrm{LO}}}
=\sup_{X\neq0}\frac{\|\mathcal E(X)\|_{W_1}}{\|X\|_{W_1}}
=\max_{i\in[n]}\|\Theta_i\|.
\]
\end{theorem}

\begin{proof}
Let $\rho\sim_i\sigma$ and put $\mathcal E_{\bar i}=\bigotimes_{j\neq i}\mathcal E_j$. Since $\mathcal E_{\bar i}$ commutes with every channel on register $i$, the states $\rho'=(\id_i\otimes\mathcal E_{\bar i})(\rho)$ and $\sigma'=(\id_i\otimes\mathcal E_{\bar i})(\sigma)$ are again neighbors at register $i$, and $X=\rho'-\sigma'$ satisfies $\Tr_iX=0$. If $\|\Theta_i\|=0$, then $\mathcal E(\rho-\sigma)=(\mathcal E_i\otimes\id)(X)=0$. Otherwise \cref{lem:signed-unitary} gives
\[
\mathcal E(\rho-\sigma)=(\mathcal E_i\otimes\id)(X)=\|\Theta_i\|\sum_kp_k\epsilon_k\bigl(\rho_k-\sigma_k\bigr),
\]
where $\rho_k=(U_k\otimes I)\rho'(U_k\otimes I)^\dagger$ and similarly $\sigma_k$. Conjugating both members of a neighboring pair by the same unitary on register $i$ yields a neighboring pair, so each $\rho_k-\sigma_k$ is a move at register $i$, and the symmetry of $\kappa_i$ handles the signs. Hence $\Tr[H\mathcal E(\rho-\sigma)]\leq\|\Theta_i\|\kappa_i(H)$, which is the first inequality. Equal-marginal pairs are also preserved by $\id_i\otimes\mathcal E_{\bar i}$ and by unitaries on register $i$, which gives the second.

By~\eqref{eq:transport-duality}, the sitewise bounds give $\|\mathcal E(X)\|\leq\max_i\|\Theta_i\|\,\|X\|$ for both norms. For the lower bound, choose $i$ attaining the maximum, a unit vector $v$ with $|\Theta_iv|=\|\Theta_i\|$, pure qubit states $\psi_\pm$ with Bloch vectors $\pm v$, and a fixed state $\omega$ on the other registers. The pair $\psi_\pm\otimes\omega$ is a single orthogonal move, so its difference has norm $1$ in both norms, while its image has trace norm $2\|\Theta_i\|$ and hence norm at least $\|\Theta_i\|$.
\end{proof}

The two norms thus have the same coefficient, although they are different norms, and the coefficient sees only the linear part of each channel, so nonunital noise costs nothing extra. For the amplitude-damping channel with damping probability $\eta$, $\Theta=\operatorname{diag}(\sqrt{1-\eta},\sqrt{1-\eta},1-\eta)$, so
\begin{equation}
\sup_{X\neq0}\frac{\|\mathrm{AD}_\eta^{\otimes n}(X)\|}{\|X\|}=\sqrt{1-\eta}\qquad(0\leq\eta\leq1)
\label{eq:transport-ad}
\end{equation}
in both norms and for every $n$. Generalized amplitude damping at any temperature has the same coefficient, since temperature changes only the translation, and the depolarizing channel $\Dep_p$ of \cref{sec:global} has $\Theta=(1-p)I$ and coefficient $1-p$. \Cref{tab:transport-comparison} compares these values with earlier bounds on the $W_1$ coefficient.

\begin{table}[ht]
\centering
\small
\caption{Contraction coefficients of $\mathcal E^{\otimes n}$ for the $W_1$ norm, in our parametrization; De Palma et al.~\cite{DePalmaMarvianTrevisanLloyd2021} write $1-\eta$ and $1-p$ as their parameter $p$. The bound from~\cite{ShaoZhaoChengLiu2026} combines their diamond-norm computation (349) with Proposition~11 of~\cite{DePalmaMarvianTrevisanLloyd2021}. By \cref{thm:transport-contraction}, the exact values also hold for $\|\cdot\|_{\mathrm{LO}}$, for every $n$.}
\label{tab:transport-comparison}
\begin{tabularx}{\linewidth}{@{}l>{\raggedright\arraybackslash}X>{\raggedright\arraybackslash}p{2.2cm}@{}}
\toprule
Channel & Earlier bounds & Exact value\\
\midrule
$\mathrm{AD}_\eta$ & \rev{$\leq2\sqrt{1-\eta}/(2-\sqrt{1-\eta})$, nontrivial for $\eta>5/9$~\cite{ShaoZhaoChengLiu2026,DePalmaMarvianTrevisanLloyd2021};} $\leq2\sqrt{(1-\eta)/\eta}$ for $\eta\geq4/5$ \cite[Example~1]{DePalmaMarvianTrevisanLloyd2021}; $\leq4\sqrt{1-\eta}$ \cite[Eq.~(7.77)]{GeorgeHircheNuradhaWilde2026} & $\sqrt{1-\eta}$\\
generalized $\mathrm{AD}_\eta$ & $\leq4\sqrt{1-\eta}$ \cite[Eq.~(7.77)]{GeorgeHircheNuradhaWilde2026} & $\sqrt{1-\eta}$\\
$\Dep_p$ & $=1-p$ \cite[Prop.~12]{DePalmaMarvianTrevisanLloyd2021} & $1-p$\\
\bottomrule
\end{tabularx}
\end{table}

\rev{For amplitude damping, the sharpest earlier bound exceeds the exact value by the factor $2/(2-\sqrt{1-\eta})$, which is $3/2$ at $\eta=5/9$ and tends to $1$ as $\eta\to1$; for $\eta\leq5/9$ none of the bounds in the table is below one.} The depolarizing row is the one case already known exactly, and the theorem reproduces it.

The theorem also explains why the maximum rule appears once more. A tensor product contracts the transport norms by the worst factor among its components, as in the restricted maximum rule of \cref{thm:restricted-maximum}, and for the same reason: the change happens at one qubit register, and the rest of the system enters only through its marginal. At $\gamma=1$ the analogy becomes an identity of privacy profiles.

\begin{corollary}[The maximum rule at \texorpdfstring{$\gamma=1$}{gamma = 1}]
\label{cor:transport-endpoint}
Let $\mathcal A=\bigotimes_{i=1}^n\mathcal A_i$ be a tensor product of qubit channels with Bloch matrices $\Theta_i$. Then $\Delta^{\mathrm{ALL}}_{\mathcal A,i}(1)=\|\Theta_i\|$ for every $i$, and $\Delta^{\mathsf M}_{\mathcal A}(1)=\max_i\|\Theta_i\|$ for every measurement class $\mathsf M$.
\end{corollary}

\begin{proof}
An effect satisfies $\kappa_i(M)\leq1$, so \cref{thm:transport-contraction} and~\eqref{eq:transport-bridge} give $\Delta^{\mathrm{ALL}}_{\mathcal A,i}(1)\leq\|\Theta_i\|$. Conversely, by~\eqref{eq:max-lower-bound} every profile at register $i$ is at least the standalone profile $\Delta_i(1)$. For $M=(aI+m\cdot\sigma)/2$, the acceptance probability of $\mathcal A_i(\rho)$ at Bloch vector $x$ is $(a+m\cdot t_i+(\Theta_i^{T}m)\cdot x)/2$, whose spread over the Bloch ball is $|\Theta_i^{T}m|$; rank-one projections have $|m|=1$, so $\Delta_i(1)=\|\Theta_i\|$.
\end{proof}

So against unrestricted observers the maximum rule holds exactly at $\gamma=1$, although it fails at $\gamma=9$ for two depolarizing qubits with $p=1/5$ (\cref{prop:depol-separation}). The global advantage of \cref{sec:global} is a phenomenon of the asymmetric comparison at $\gamma>1$, invisible to the symmetric transport distance.

\subsection{Application: Noisy Circuits Forget Their Input}
\label{subsec:transport-circuits}

A noisy quantum circuit gradually loses the information carried by its input, and an exact contraction coefficient quantifies how fast. Consider $n$ qubits evolving by layers $\mathcal T=\mathcal E^{\otimes n}\circ G$, where $G$ is any layer of gates acting on disjoint pairs of qubits and $\mathcal E$ is a qubit channel with $\|\Theta\|=s$. The gates may be arbitrary channels on their pairs and may change from layer to layer. Noise contracts each move by $s$, but a gate can spread a move at one qubit over two, and the next lemma bounds this spreading.

\begin{lemma}[Gate layers]
\label{lem:transport-gates}
For a gate layer $G$ and a qubit $i$ that belongs to the pair $\{i,j\}$ of $G$,
\[
\kappa_i(G^\dagger H)\leq\tfrac32\bigl(\kappa_i(H)+\kappa_j(H)\bigr).
\]
For a qubit that $G$ leaves idle, $\kappa_i(G^\dagger H)\leq\kappa_i(H)$. The same bounds hold for $\lambda_i$.
\end{lemma}

The idea of the proof is that after the gate, the two outputs agree outside $\{i,j\}$, so their difference can be undone by fully depolarizing first qubit $i$ and then qubit $j$; a Pauli twirl writes each depolarization step as moves of total weight $3/4$. The details are in \cref{app:transport-gates}.

Each layer therefore multiplies $\max_i\kappa_i$ and $\max_i\lambda_i$ of the observables by at most $3s$, and so contracts both norms by at most $3s$. A difference of two states on $n$ qubits has $W_1$ norm at most $n$~\cite[Prop.~2]{DePalmaMarvianTrevisanLloyd2021}, and the trace norm is at most twice the $W_1$ norm, which gives the following.

\begin{corollary}[Finite memory of noisy circuits]
\label{cor:transport-memory}
If $s=\|\Theta\|<1/3$, then for any layers $\mathcal T_1,\ldots,\mathcal T_\ell$ of the above form and any states $\rho,\sigma$,
\[
\bigl\|\mathcal T_\ell\cdots\mathcal T_1(\rho)-\mathcal T_\ell\cdots\mathcal T_1(\sigma)\bigr\|_1\leq2n(3s)^\ell .
\]
In particular, for every $m\leq\ell$ and every fixed state $\omega$, the output $\mathcal T_\ell\cdots\mathcal T_1(\rho)$ is within $2n(3s)^m$ in trace norm of $\mathcal T_\ell\cdots\mathcal T_{\ell-m+1}(\omega)$, which depends neither on $\rho$ nor on the first $\ell-m$ layers.
\end{corollary}

The corollary says that only the last $O(\log n)$ layers matter, so the output can be simulated from a fixed state by a shallow circuit. For amplitude damping, the condition $3\sqrt{1-\eta}<1$ reads $\eta>8/9$. The same scheme, with the same gate factor $3$ but a nonsharp estimate of the noise contraction, appears in recent work on noise-induced shallow circuits~\cite{MeleEtAl2026} and on the complexity of tensor-network simulation of noisy circuits~\cite{ShaoZhaoChengLiu2026}; the latter derives the condition $\eta>45/49$ for one-dimensional circuits under amplitude damping. Substituting \cref{thm:transport-contraction} into the same argument extends that conclusion to $8/9<\eta\leq45/49$. Neither the gate factor $3$ nor the threshold $8/9$ is claimed to be optimal.

\subsection{Computing the Dual Seminorm}
\label{subsec:transport-compute}

The dual seminorm $\kappa_i$ is a supremum over local channels and input states, the same nonconvex optimization as the profile itself, and the characterization of \cref{sec:characterization} applies to it. At $\gamma=1$, the program $L_{\gamma,i}$ of \cref{subsec:equal-marginal-relaxation} becomes $\lambda_i$, and the duality of \cref{lem:equal-marginal-duality}, whose proof does not use the dimension of register $i$, reads
\begin{equation}
\lambda_i(H)=\min\bigl\{\delta:\ H\preceq I_i\otimes Z\preceq H+\delta I\ \text{for some Hermitian }Z\text{ on }\mathcal H_{\bar i}\bigr\}.
\label{eq:transport-lambda}
\end{equation}
For qubit registers, the three reductions of \cref{subsec:three-reductions} never use that the observable is a pullback: compression uses only that the deficit is linear in the pair, and the other two are stated for arbitrary Hermitian operators. They therefore compute $\kappa_i$ for every $H$.

\begin{proposition}[Compressed formula for the transport seminorm]
\label{prop:transport-compressed}
If $\dim\mathcal H_i=2$, then for every Hermitian $H$,
\[
\kappa_i(H)=\max_{S\subseteq\mathcal H_{\bar i},\ 1\leq\dim S\leq2}\lambda_i(H_S),
\qquad
H_S\coloneqq(I_i\otimes V_S^\dagger)H(I_i\otimes V_S),
\]
where $V_S$ is an isometry onto $S$, and each $\lambda_i(H_S)$ is a semidefinite program on $\mathbb C^2\otimes\mathbb C^{\dim S}$.
\end{proposition}

\begin{proof}
\Cref{lem:two-dimensional-reduction} restricts the supremum defining $\kappa_i(H)$ to pairs supported on $\mathcal H_i\otimes S$ with $\dim S\leq2$; such pairs have equal marginals, so $\kappa_i(H)\leq\max_S\lambda_i(H_S)$. Conversely, by \cref{lem:pure-member-optimality,lem:pure-source-reachability} each $\lambda_i(H_S)$ has an optimal pair that is neighboring at register $i$, and embedding it through $I_i\otimes V_S$ preserves the deficit. The maximum is attained because the two-dimensional subspaces form a compact set on which $\lambda_i(H_S)$ is continuous.
\end{proof}

When the complement is a single qubit, the whole complement is two-dimensional and no compression is needed.

\begin{corollary}[The two norms agree on two qubits]
\label{cor:transport-two-qubits}
On $\mathbb C^2\otimes\mathbb C^2$, $\kappa_i=\lambda_i$ for $i=1,2$, and therefore $\|X\|_{\mathrm{LO}}=\|X\|_{W_1}$ for every traceless Hermitian $X$.
\end{corollary}

\begin{proof}
For $n=2$ take $S$ to be the whole complement in \cref{prop:transport-compressed}. The two dual seminorms coincide, and so do the norms by~\eqref{eq:transport-duality}.
\end{proof}

The comparison constant $2(1-d^{-2})$ of~\cite{DePalmaMarvianTrevisanLloyd2021} equals $3/2$ for qubits, so it is not attained on two qubits. On larger systems the compression is essential: the next subsection exhibits an observable with $\lambda>\kappa$, so the full program~\eqref{eq:transport-lambda} can overestimate $\kappa_i$ when the complement is larger than a qubit.

\subsection{Beyond Two Qubits: The Norms Separate}
\label{subsec:transport-qudits}

\Cref{lem:signed-unitary} uses two facts special to qubits: every orthogonal $3\times3$ matrix is $\pm$ a rotation, and rotations are unitary conjugations. Beyond two qubits the conclusions change, in three steps: an observable that an equal-marginal pair can move but a local operation cannot; an encoding that hides the unchanged side from every single qubit, which separates the norms on five qubits; and a purification inside one register, which makes local noise increase the local-operation norm. Proofs are in \cref{app:transport-witness}.

\paragraph{The witness.} Let $A$ be a qubit and $R$ a qutrit, and consider the orthonormal vectors
\[
u_0=\tfrac{\sqrt2|00\rangle+|11\rangle}{\sqrt3},\quad
u_1=\tfrac{|01\rangle+\sqrt2|12\rangle}{\sqrt3},\quad
v_0=\tfrac{\sqrt2|01\rangle-|12\rangle}{\sqrt3},\quad
v_1=\tfrac{|02\rangle-\sqrt2|10\rangle}{\sqrt3}
\]
in $A\otimes R$. Let $P_U$ and $P_V$ project onto $\mathcal U=\operatorname{span}\{u_0,u_1\}$ and $\mathcal V=\operatorname{span}\{v_0,v_1\}$, and let $N=\tfrac12I+\tfrac12(P_U-P_V)$. The states $P_U/2$ and $P_V/2$ have the same marginal $I_3/3$ on $R$ and are separated perfectly by $N$, so $\lambda_A(N)=1$. A channel on $A$ cannot do as well: if a pure state lies near $\mathcal U$ and its image lies near $\mathcal V$, their marginals on $R$ must be close, but the marginals of states in $\mathcal U$ and in $\mathcal V$ stay at Hilbert--Schmidt distance at least $1/\sqrt6$ (\cref{app:witness-marginals}). A gentle-projection argument turns this into $\kappa_A(N)\leq95/96$ (\cref{lem:transport-witness}).

\paragraph{Hiding the complement.} To separate the norms for qubit registers, encode $R$ into four qubits by three codewords of the $[[4,2,2]]$ code,
\[
V|0\rangle=\tfrac{|0000\rangle+|1111\rangle}{\sqrt2},\qquad
V|1\rangle=\tfrac{|0011\rangle+|1100\rangle}{\sqrt2},\qquad
V|2\rangle=\tfrac{|0101\rangle+|1010\rangle}{\sqrt2}.
\]
For every one-qubit matrix $K$ acting on a code qubit $j$,
\begin{equation}
V^\dagger K_jV=\tfrac{\Tr K}{2}I_3 ,
\label{eq:transport-code}
\end{equation}
because the codewords have disjoint supports and each averages two complementary bitstrings. A single code qubit thus carries no information about the encoded qutrit, so a channel on it moves the encoded witness by at most $1/2$, while a channel on $A$ moves it by at most $95/96$ as before.

\begin{proposition}[The two norms differ]
\label{prop:transport-separation}
On five qubits there is a traceless Hermitian $X$ with $\|X\|_{W_1}=1$ and $\|X\|_{\mathrm{LO}}\geq96/95$.
\end{proposition}

The operator $X$ is the encoded difference of $P_U/2$ and $P_V/2$, a single equal-marginal move, and the encoded witness certifies the lower bound through~\eqref{eq:transport-duality}.

\paragraph{Local noise can increase the norm.} By \cref{thm:transport-contraction}, local qubit noise never increases either norm. With a larger register this fails for the local-operation norm. Add an ancilla qubit $E$ to the register containing $A$ and purify $P_U/2$ inside it. The pure state and $P_V/2$ have the same marginal on the code qubits, so by \cref{lem:pure-source-reachability} their difference $X$ is a single local-operation move. Discarding $E$ destroys the coherence that made the move local and returns the separated pair of \cref{prop:transport-separation}.

\begin{proposition}[A local channel that increases the norm]
\label{prop:transport-erasure}
For five registers, the first of dimension four and the others qubits, there are a difference $X$ of neighbors at the first register and a channel $\mathrm{Er}$ on that register, which discards a qubit and replaces it by $|0\rangle$, such that $\|X\|_{\mathrm{LO}}\leq1$ and $\|\mathrm{Er}(X)\|_{\mathrm{LO}}\geq96/95$.
\end{proposition}

The same holds for registers all of dimension four, and along the noise semigroup generated by $\mathrm{Er}-\id$ after time $\log24$ (\cref{app:transport-witness}). No product of one-site contraction factors can therefore describe the local-operation norm in higher dimensions. The constants are not claimed to be optimal.

\subsection{Outlook}
\label{subsec:transport-outlook}

The connection runs in both directions: privacy tools determine the contraction and the dual of the transport norms, and transport gives the profile at $\gamma=1$ an operational meaning as a cost of local changes. Several questions remain. The exact contraction coefficient for registers of dimension greater than two is unknown, and \cref{prop:transport-erasure} shows that it is not governed by the linear part of the channel alone. The profile at $\gamma>1$ defines a family of asymmetric transport costs, which we have not studied. Finally, the gate factor $3$ in \cref{lem:transport-gates} is a crude estimate, and a sharper bound would improve \cref{cor:transport-memory} directly.

\appendix
\section{Routine Calculations}
\label{app:calculations}

This appendix collects calculations that are routine but would interrupt the main text: the witness probabilities of \cref{subsec:depolarizing-benchmark}, the scalar form of the two-qubit programs of \cref{subsec:depol-variational}, and the proofs and calculations for the noisy-circuit lemma and the transport witness of \cref{subsec:transport-circuits,subsec:transport-qudits}.

\subsection{The Witness at General Noise}
\label{app:witness-general}

We verify the formulas~\eqref{eq:depol-general-probs} for the witness of \cref{subsec:depolarizing-benchmark}; at $q=4/5$ they give the values $301/500$ and $153/2500$ of~\eqref{eq:depol-probs}. Write $u=\sqrt{1-q^2}/2$ and $|\phi^+\rangle=(|00\rangle+|11\rangle)/\sqrt2$. The Kraus operators satisfy $K_0^\dagger K_0+K_1^\dagger K_1=\operatorname{diag}(1,u^2)+\operatorname{diag}(0,1-u^2)=I_2$. Applying them to the first qubit of $\rho=|\phi^+\rangle\langle\phi^+|$ gives
\[
\sigma=\frac12\Bigl(|00\rangle\langle00|+u^2|11\rangle\langle11|-u\bigl(|00\rangle\langle11|+|11\rangle\langle00|\bigr)+(1-u^2)|01\rangle\langle01|\Bigr),
\]
whose marginal on the second qubit is $I_2/2$, as is that of $\rho$. The channel $\Dep_p^{\otimes2}$ is self-adjoint, so each event probability equals $\Tr[H\omega]$ with $H=\Dep_p^{\otimes2}(|m_q\rangle\langle m_q|)$. In the computational basis, a direct calculation using $\Dep_p(|0\rangle\langle1|)=q|0\rangle\langle1|$ and $\Dep_p(|a\rangle\langle a|)=q|a\rangle\langle a|+pI_2/2$ gives
\[
4H=\begin{pmatrix}1-q^2&0&0&2q^2\sqrt{1-q^2}\\0&1-q^2&0&0\\0&0&1-q^2&0\\2q^2\sqrt{1-q^2}&0&0&1+3q^2\end{pmatrix},
\]
which is~\eqref{eq:depol-xmatrix} at $d=q$. Hence
\[
\Tr[H\rho]=\frac{(1-q^2)+(1+3q^2)+4q^2\sqrt{1-q^2}}{8}=a(q),
\]
and
\[
\Tr[H\sigma]=\frac18\Bigl((1-q^2)+(1+3q^2)u^2-4q^2u\sqrt{1-q^2}+(1-q^2)(1-u^2)\Bigr)=b(q),
\]
where the last equality uses $u^2=(1-q^2)/4$ and $u\sqrt{1-q^2}=(1-q^2)/2$. The partial transpose of $|m_q\rangle\langle m_q|$ has the eigenvalue $-\sqrt{1-q^2}/2$, which is $-3/10$ at $q=4/5$, so the event is not PPT for any $0<q<1$.

\subsection{A Scalar SDP for the Two-Qubit Profile}
\label{app:depol-scalar}

This subsection reduces each fixed-test program $L_{\gamma,1}(H_{p,d})$ of \cref{cor:depol-sdp} to scalar conditions. \rev{In the computational basis} $\{|00\rangle,|01\rangle,|10\rangle,|11\rangle\}$, its test operator has the form
\begin{equation}
4H_{p,d}=
\begin{pmatrix}
a&0&0&c\\
0&b&0&0\\
0&0&b&0\\
c&0&0&e
\end{pmatrix},
\label{eq:depol-xmatrix}
\end{equation}
with
\begin{equation}
\begin{aligned}
a&=1+q^2-2qd, & b&=1-q^2,\\
c&=2q^2\sqrt{1-d^2}, & e&=1+q^2+2qd.
\end{aligned}
\label{eq:depol-abcdef}
\end{equation}
The symmetry of this matrix allows the dual operator from \cref{lem:equal-marginal-duality} to be chosen diagonal, reducing its semidefinite inequalities to two-by-two blocks.

\begin{corollary}[Scalar form of the fixed-test deficit]
\label{cor:depol-scalar}
For $0<p\le1$, $0\le d\le1$, and $\gamma\ge1$, the value $L_{\gamma,1}(H_{p,d})$ is the least real $\delta$ for which there exist $z_0,z_1\in\mathbb R$ such that
\begin{align}
\max\{a,b\}&\le z_0\le\gamma\min\{a,b\}+4\delta,\notag\\
\max\{b,e\}&\le z_1\le\gamma\min\{b,e\}+4\delta,\label{eq:depol-scalar-conditions}\\
(z_0-a)(z_1-e)&\ge c^2,\notag\\
(\gamma a+4\delta-z_0)(\gamma e+4\delta-z_1)&\ge\gamma^2c^2.\notag
\end{align}
\end{corollary}

\begin{proof}
By \cref{lem:equal-marginal-duality}, $L_{\gamma,1}(H_{p,d})$ is the minimum $\delta$ for which some Hermitian $Z$ satisfies
\begin{equation}
H_{p,d}\preceq I_2\otimes Z
\preceq\gamma H_{p,d}+\delta I_4.
\label{eq:depol-scalar-dual}
\end{equation}
The test $H_{p,d}$ is invariant under $U_\theta\otimes\overline{U_\theta}$, where $U_\theta=\operatorname{diag}(1,e^{i\theta})$. Averaging a feasible dual operator over these unitaries preserves both inequalities in \eqref{eq:depol-scalar-dual} and removes the off-diagonal entries of $Z$. We may therefore set $Z=\operatorname{diag}(z_0,z_1)/4$.

After multiplying by four, the lower inequality in \eqref{eq:depol-scalar-dual} becomes
\begin{equation}
 z_0,z_1\ge b,
\qquad
\begin{pmatrix}z_0-a&-c\\-c&z_1-e\end{pmatrix}\succeq0,
\label{eq:depol-scalar-low}
\end{equation}
while the upper inequality becomes
\begin{equation}
 z_0,z_1\le\gamma b+4\delta,
\qquad
\begin{pmatrix}
\gamma a+4\delta-z_0&\gamma c\\
\gamma c&\gamma e+4\delta-z_1
\end{pmatrix}\succeq0.
\label{eq:depol-scalar-up}
\end{equation}
The nonnegativity of the diagonal entries and determinants of these two matrices is equivalent to \eqref{eq:depol-scalar-conditions}. Dual attainment follows from \cref{lem:equal-marginal-duality}.
\end{proof}

The optimized $\delta$ can be negative, since $L_{\gamma,1}$ is a signed fixed-event deficit. In \cref{cor:depol-sdp}, the standalone branch includes the empty event and makes the full profile nonnegative. At $\delta=0$, the conditions in \cref{cor:depol-scalar} give a pure-privacy certificate for the fixed test; allowing arbitrary $\delta$ computes its contribution to the full profile.

\subsection{Two Lemmas on Qubit Channels and Gates}
\label{app:transport-gates}

\begin{proof}[Proof of \cref{lem:signed-unitary}]
Write $X=\sum_{b\in\{x,y,z\}}\sigma_b\otimes X_b$; there is no $I\otimes X_0$ term because $\Tr_1X=0$. The translation $t$ enters only through $\mathcal E(I)$, so $(\mathcal E\otimes\id)(X)=\sum_{a,b}\Theta_{ab}\,\sigma_a\otimes X_b$ depends on $\mathcal E$ only through $\Theta$. Take a singular value decomposition $\Theta/\|\Theta\|=Q_1\operatorname{diag}(a_1,a_2,a_3)Q_2$ with $Q_1,Q_2$ orthogonal and $0\leq a_j\leq1$. Each $\operatorname{diag}(a_1,a_2,a_3)$ is the average of the eight sign matrices $\operatorname{diag}(\pm1,\pm1,\pm1)$ with product weights $\prod_j(1\pm a_j)/2$, so $\Theta/\|\Theta\|$ is a convex combination of orthogonal matrices $O_k$. In dimension three, $O_k=\epsilon_kR_k$ with $\epsilon_k=\det O_k$ and $R_k$ a rotation, and every rotation is the Bloch action of a unitary conjugation, $U_k\sigma_bU_k^\dagger=\sum_a(R_k)_{ab}\sigma_a$. If $\|\Theta\|=0$ then $\Theta=0$.
\end{proof}

\begin{proof}[Proof of \cref{lem:transport-gates}]
Let $\rho\sim_i\sigma$. Gates on other pairs commute with the change at $i$, so we may assume that $G$ acts only on $\{i,j\}$; then $\xi=G(\rho)$ and $\zeta=G(\sigma)$ agree after discarding registers $i$ and $j$. Write $\Dep_1^{(k)}$ for the completely depolarizing channel $X\mapsto\Tr(X)I/2$ on register $k$. Since $\Dep_1^{(i)}\Dep_1^{(j)}\xi=\Dep_1^{(i)}\Dep_1^{(j)}\zeta$,
\[
\xi-\zeta=\bigl[\xi-\Dep_1^{(i)}\xi\bigr]+\bigl[\Dep_1^{(i)}\xi-\Dep_1^{(j)}\Dep_1^{(i)}\xi\bigr]-\bigl[\zeta-\Dep_1^{(i)}\zeta\bigr]-\bigl[\Dep_1^{(i)}\zeta-\Dep_1^{(j)}\Dep_1^{(i)}\zeta\bigr].
\]
For any state $\omega$, the Pauli twirl gives $\omega-\Dep_1^{(k)}\omega=\frac14\sum_{P\in\{\sigma_x,\sigma_y,\sigma_z\}}(\omega-P_k\omega P_k)$, three moves at register $k$ with total weight $3/4$. The four brackets therefore contribute at most $\frac34$ times $\kappa_i(H)$, $\kappa_j(H)$, $\kappa_i(H)$, and $\kappa_j(H)$. An idle qubit is unaffected by $G$, and equal-marginal pairs are handled in the same way.
\end{proof}

\subsection{The Transport Witness}
\label{app:transport-witness}

This subsection proves the results of \cref{subsec:transport-qudits}, with $u_0,u_1,v_0,v_1$, $\mathcal U$, $\mathcal V$, and $V$ as defined there. The changed register may carry an ancilla, so we state the witness bound with one.

\begin{lemma}[Witness bound]
\label{lem:transport-witness}
Let $F$ be a finite-dimensional space with a unit vector $|0\rangle_F$, and let $R$ be any space containing an isometric copy of $\mathbb C^3$, in which $u_0,u_1,v_0,v_1$ are read as vectors of $A\otimes R$. Let $P_U,P_V$ be the projections on $A\otimes F\otimes R$ onto $\mathcal U\otimes|0\rangle_F$ and $\mathcal V\otimes|0\rangle_F$, and let $N=\tfrac12I+\tfrac12(P_U-P_V)$. For every channel $\Phi$ on $A\otimes F$, $\|N-\Phi^\dagger(N)\|_\infty\leq95/96$. Consequently, with $A\otimes F$ as the changed register and $R$ as its complement, $\kappa_{AF}(N)\leq95/96$, whereas $\lambda_{AF}(N)=1$.
\end{lemma}

\begin{proof}
Fix $\Phi$. The quantity $\Tr[N(\rho-(\Phi\otimes\id)(\rho))]=\Tr[(N-\Phi^\dagger(N))\rho]$ is linear in $\rho$, so it suffices to bound it for pure $\rho$. Write $\sigma=(\Phi\otimes\id)(\rho)$, and put $a=1-\Tr[P_U\rho]$ and $b=1-\Tr[P_V\sigma]$. The eigenvalues of $N$ on the range of $P_U$, on the range of $P_V$, and on their orthogonal complement are $1$, $0$, and $1/2$, so $\Tr[N\rho]\leq1-a/2$ and $\Tr[N\sigma]\geq b/2$, and
\[
\Tr[N(\rho-\sigma)]\leq1-\tfrac{a+b}{2}.
\]

It remains to bound $a+b$ from below. Let $\tilde\rho$ and $\tilde\sigma$ be the normalized projections of $\rho$ onto the range of $P_U$ and of $\sigma$ onto the range of $P_V$; if a projection vanishes, take any state on the corresponding range, pure in the first case. Then $\tilde\rho=|\chi\rangle\langle\chi|\otimes|0\rangle\langle0|_F$ with a unit vector $|\chi\rangle\in\mathcal U$, and $\tilde\sigma=\tau\otimes|0\rangle\langle0|_F$ with a state $\tau$ supported on $\mathcal V$. These projections are gentle: $\|\rho-\tilde\rho\|_1\leq2\sqrt a$ and $\|\sigma-\tilde\sigma\|_1\leq2\sqrt b$. Indeed, if $\varphi$ is a unit vector and $\Pi$ a projection with $\|\Pi\varphi\|^2=1-a$, then $\Pi\varphi/\|\Pi\varphi\|$ has squared overlap $1-a$ with $\varphi$, so the two pure states are at trace distance $\sqrt a$; for $\sigma$, apply this to a purification and trace out the purifying system. The states $\rho$ and $\sigma$ have equal marginals on $R$, and partial trace is contractive, so
\[
\|\Tr_A\chi-\Tr_A\tau\|_1=\|\Tr_{AF}\tilde\rho-\Tr_{AF}\tilde\sigma\|_1\leq2\sqrt a+2\sqrt b,
\]
writing $\chi=|\chi\rangle\langle\chi|$. Let $x$ and $y$ be the Bloch vectors of $\chi$ and $\tau$ in the frames $\{u_0,u_1\}$ and $\{v_0,v_1\}$, so that $|x|=1$ and $|y|\leq1$. By~\eqref{eq:witness-marginal-gap} in \cref{app:witness-marginals}, $\|\Tr_A\chi-\Tr_A\tau\|_2^2\geq1/6$, and the trace norm dominates the Hilbert--Schmidt norm, so $2\sqrt a+2\sqrt b\geq1/\sqrt6$. Hence $a+b\geq(\sqrt a+\sqrt b)^2/2\geq1/48$, and $\Tr[N(\rho-\sigma)]\leq1-1/96=95/96$.

The reversed difference $\Tr[N(\sigma-\rho)]$ is bounded in the same way with the roles of $\mathcal U$ and $\mathcal V$ exchanged: now $\rho$ is projected onto $\mathcal V$ and $\sigma$ onto $\mathcal U$, and~\eqref{eq:witness-marginal-gap} is symmetric in $x$ and $y$. Since $N-\Phi^\dagger(N)$ is Hermitian, the two bounds give $\|N-\Phi^\dagger(N)\|_\infty\leq95/96$, and taking the supremum over $\Phi$ and $\rho$ gives $\kappa_{AF}(N)\leq95/96$. Finally, $\tfrac12P_U$ and $\tfrac12P_V$ have equal marginals on $R$ and give the value $1$, so $\lambda_{AF}(N)\geq1$; since $N$ is an effect, $\lambda_{AF}(N)\leq1$.
\end{proof}

\paragraph{The encoded witness.} For a space $F$ as in \cref{lem:transport-witness}, let $W=I_{AF}\otimes V$, $\widehat P_U=WP_UW^\dagger$, $\widehat P_V=WP_VW^\dagger$, and $\widehat N=\tfrac12I+\tfrac12(\widehat P_U-\widehat P_V)$ on $A\otimes F$ and the four code qubits. We show that $\kappa_{AF}(\widehat N)\leq95/96$ and $\kappa_j(\widehat N)\leq1/2$ for each code register $j$.

Every channel $\Phi$ on $A\otimes F$ has Kraus operators of the form $K\otimes I$, which satisfy $(K\otimes I)W=W(K\otimes I_3)$. Hence $\widehat N-\Phi^\dagger(\widehat N)=W(N-\Phi^\dagger(N))W^\dagger$, whose operator norm is at most $95/96$ by \cref{lem:transport-witness}. For a code register $j$ and a Kraus operator $K$ of a channel on $j$, \eqref{eq:transport-code} gives $W^\dagger K_jW=\tfrac{\Tr K}{2}I$, so $\widehat P_VK_j\widehat P_U=\tfrac{\Tr K}{2}WP_VP_UW^\dagger=0$, and likewise $\widehat P_UK_j\widehat P_V=0$. Therefore $\widehat P_U\Phi^\dagger(\widehat P_V)\widehat P_U=0$, so the positive operator $\Phi^\dagger(\widehat P_V)\preceq I$ is supported orthogonally to $\widehat P_U$ and $\widehat P_U+\Phi^\dagger(\widehat P_V)\preceq I$; likewise $\widehat P_V+\Phi^\dagger(\widehat P_U)\preceq I$. These give
\[
-I\preceq\widehat P_U-\widehat P_V-\Phi^\dagger(\widehat P_U)+\Phi^\dagger(\widehat P_V)\preceq I,
\]
so $\|\widehat N-\Phi^\dagger(\widehat N)\|_\infty\leq1/2$.

\begin{proof}[Proof of \cref{prop:transport-separation}]
Take $F$ trivial, so that $A$ and the four code qubits are the five registers, and set $X=\tfrac12(\widehat P_U-\widehat P_V)$. Its marginals on the last four qubits are both $V(I_3/3)V^\dagger$, so $X\in\mathcal C_{\mathrm{EM}}$ and $\|X\|_{W_1}\leq1$. The projections $\widehat P_U$ and $\widehat P_V$ are orthogonal of rank two, so $\|X\|_1=2$ and $\|X\|_{W_1}\geq\tfrac12\|X\|_1=1$. Finally $\Tr[\widehat NX]=\tfrac14\Tr[(P_U-P_V)^2]=1$, and $\max_i\kappa_i(\widehat N)\leq95/96$ by the encoded witness bound, so~\eqref{eq:transport-duality} gives $\|X\|_{\mathrm{LO}}\geq96/95$.
\end{proof}

\begin{proof}[Proof of \cref{prop:transport-erasure}]
Let the first register be $A\otimes E$ with an ancilla qubit $E$, and apply the encoded witness bound with $F=E$ and $|0\rangle_F=|0\rangle_E$; now $\widehat P_U$ and $\widehat P_V$ include the factor $|0\rangle\langle0|_E$. Let $\hat u_k=(I\otimes V)u_k$,
\[
|\psi\rangle=\tfrac{1}{\sqrt2}\bigl(\hat u_0\otimes|0\rangle_E+\hat u_1\otimes|1\rangle_E\bigr),\qquad
\alpha=|\psi\rangle\langle\psi|,\qquad
\beta=\tfrac12\widehat P_V,
\]
and let $\mathrm{Er}(Z)=\Tr_E(Z)\otimes|0\rangle\langle0|_E$ discard the ancilla. Tracing out the first register gives $V(I_3/3)V^\dagger$ for both states, by \cref{app:witness-marginals}. Since $\alpha$ is pure, \cref{lem:pure-source-reachability} supplies a channel on the first register mapping $\alpha$ to $\beta$, so $X=\alpha-\beta\in\mathcal C_{\mathrm{LO}}$ and $\|X\|_{\mathrm{LO}}\leq1$. The erasure $\mathrm{Er}$ removes the off-diagonal blocks in $E$, so $\mathrm{Er}(\alpha)=\tfrac12\widehat P_U$ and $\mathrm{Er}(\beta)=\beta$, and $\mathrm{Er}(X)=\tfrac12(\widehat P_U-\widehat P_V)$. By the encoded witness bound $\max_i\kappa_i(\widehat N)\leq95/96$, while $\Tr[\widehat N\,\mathrm{Er}(X)]=\tfrac14\Tr[(\widehat P_U-\widehat P_V)^2]=1$, so $\|\mathrm{Er}(X)\|_{\mathrm{LO}}\geq96/95$ by~\eqref{eq:transport-duality}.
\end{proof}

\paragraph{Two extensions.} First, the same conclusion holds on five registers of dimension four: embed each code qubit in $\mathbb C^4$ through the levels $0$ and $1$. The compression $V^\dagger K_jV$ of a $4\times4$ matrix $K$ on register $j$ depends only on its upper-left $2\times2$ block, so~\eqref{eq:transport-code} still holds with $\Tr K$ replaced by the trace of that block, and the encoded witness bound goes through. Second, since $\mathrm{Er}$ is idempotent, the maps $\mathrm{Er}_w=(1-w)\id+w\,\mathrm{Er}$, $0\leq w\leq1$, form the semigroup generated by $\mathrm{Er}-\id$, with $w=1-e^{-\theta}$ at time $\theta$. A direct computation gives $\Tr[\widehat NX]=3/4$, so $\Tr[\widehat N\,\mathrm{Er}_w(X)]=(3+w)/4$ and
\[
\|\mathrm{Er}_w(X)\|_{\mathrm{LO}}\geq\tfrac{96}{95}\cdot\tfrac{3+w}{4}>1\qquad\text{whenever }w>\tfrac{23}{24},
\]
that is, for all times $\theta>\log24$.

\subsection{Marginals of the Transport Witness}
\label{app:witness-marginals}

We compute the marginals on $R$ used in \cref{subsec:transport-qudits}. Each witness vector has the form $u_k=\sum_{a}|a\rangle_A\otimes|w_{k,a}\rangle_R$, and the marginal of $|u_j\rangle\langle u_k|$ on $R$ is $\sum_a|w_{j,a}\rangle\langle w_{k,a}|$. For a state with Bloch vector $x$ in the frame $\{u_0,u_1\}$, that is, $\sum_{j,k}c_{jk}|u_j\rangle\langle u_k|$ with $c=(I+x\cdot\sigma)/2$, this gives
\[
F_U(x)=\frac13\begin{pmatrix}
1+x_3 & \frac{x_1-ix_2}{\sqrt2} & 0\\
\frac{x_1+ix_2}{\sqrt2} & 1 & \frac{x_1-ix_2}{\sqrt2}\\
0 & \frac{x_1+ix_2}{\sqrt2} & 1-x_3
\end{pmatrix},
\]
and for a state with Bloch vector $y$ in the frame $\{v_0,v_1\}$,
\[
F_V(y)=\frac13\begin{pmatrix}
1-y_3 & 0 & \frac{y_1+iy_2}{\sqrt2}\\
0 & 1+y_3 & \frac{y_1-iy_2}{\sqrt2}\\
\frac{y_1-iy_2}{\sqrt2} & \frac{y_1+iy_2}{\sqrt2} & 1
\end{pmatrix}.
\]
At $x=0$ and $y=0$ both equal $I_3/3$, which gives $\Tr_A\rho_U=\Tr_A\rho_V=I_3/3$. The difference $F_U(x)-F_V(y)$ has diagonal $\tfrac13(x_3+y_3,\,-y_3,\,-x_3)$, and its entries above the diagonal have moduli $\tfrac{1}{3\sqrt2}|x_1-ix_2|$, $\tfrac{1}{3\sqrt2}|(x_1-y_1)-i(x_2-y_2)|$, and $\tfrac{1}{3\sqrt2}|y_1+iy_2|$. Summing squares,
\begin{equation}
\|F_U(x)-F_V(y)\|_2^2=\tfrac29\bigl(|x|^2+|y|^2-x_1y_1-x_2y_2+x_3y_3\bigr).
\label{eq:witness-marginal-gap}
\end{equation}
The right side is symmetric in $x$ and $y$. If $|x|=1$, completing the square in $y$ gives $\tfrac29\bigl(|y-\tfrac12(x_1,x_2,-x_3)|^2+\tfrac34\bigr)\geq\tfrac16$, and if $|y|=1$ the same holds with $x$ and $y$ exchanged.

% STOC 2027 requires an AI methodology statement at the end of the paper if
% generative AI substantively affected the content or research. Minor grammar
% or copy-editing alone does not require disclosure. Customize and uncomment
% the following text if it applies; do NOT submit with placeholders.
%
% \section*{AI Methodology}
% We used [specific tool(s)] to assist with [specific research/writing tasks].
% The tools materially influenced [specific sections, proofs, or analyses].
% [Describe how the authors checked the results and references, accurately.]

% The ACM sigconf template numbers citations and references by default, which is
% the format STOC uses; no change to the bibliography style is needed.

\end{document}